\documentclass[11pt]{article}
\usepackage{fullpage}
\usepackage{enumitem}
\usepackage{graphicx}
\usepackage{caption}
\usepackage{xcolor}
\usepackage{tikz}
\usepackage{mathtools}
\usepackage{dsfont}
\usepackage{amssymb}
\usepackage{amsthm}
\IfFormatAtLeastF{2026-06-01}{\usepackage{aliascnt}}
\usepackage[bottom]{footmisc}
\usepackage[ruled,noend,linesnumbered]{algorithm2e}

\definecolor{ForestGreen}{rgb}{0.1333,0.5451,0.1333}
\usepackage[
    linktocpage=true,
    pagebackref=true,
    colorlinks,
    linkcolor=ForestGreen,
    citecolor=ForestGreen,
    bookmarks,
    bookmarksopen,
    bookmarksnumbered
]{hyperref}
\usepackage{cleveref}

\newtheorem{theorem}{Theorem}[section]
\newcommand{\newsharedtheorem}[2]{
    \ifdefined\newaliascnt
        \newaliascnt{#1}{theorem}
        \newtheorem{#1}[#1]{#2}
        \aliascntresetthe{#1}
    \else
        \newtheorem{#1}[theorem]{#2}
    \fi
}
\newsharedtheorem{corollary}{Corollary}
\newsharedtheorem{lemma}{Lemma}
\newsharedtheorem{claim}{Claim}
\newsharedtheorem{definition}{Definition}
\newsharedtheorem{remark}{Remark}
\crefname{claim}{claim}{claims}
\Crefname{claim}{Claim}{Claims}

\DeclareMathOperator{\clip}{clip}
\DeclareMathOperator{\diam}{diam}
\DeclareMathOperator{\dist}{dist}
\DeclareMathOperator{\vol}{vol}
\newcommand{\Center}{\textsc{Center}}
\newcommand{\E}{\mathbb{E}}
\newcommand{\eps}{\varepsilon}
\newcommand{\ind}{\mathbf{1}}
\newcommand{\Oh}{\widetilde{O}}

\SetKwProg{Procedure}{Procedure}{}{}
\SetKwFunction{Initialize}{Initialize}
\SetKwFunction{Insert}{Insert}
\SetKwFunction{InsertEdge}{InsertEdge}
\SetKwFunction{InsertInitialVertex}{InsertInitialVertex}
\SetKwFunction{ProcessEstimateUpdate}{ProcessEstimateUpdate}
\SetKwComment{Comment}{\textcolor{gray}{$\triangleright$\ }}{}

\title{Tight Low-Diameter Decompositions and Tree Embeddings \\ in Partially Dynamic Graphs}

\author{
    Ioannis Dorkofikis\thanks{The research leading to these results has received funding from the starting grant “A New Paradigm for Flow and Cut Algorithms” (no. TMSGI2 218022) and grant no. 200021 204787 of the Swiss National Science Foundation.} \\
    ETH Zurich \\
    \footnotesize{\texttt{ioannis.dorkofikis@inf.ethz.ch}}
    \and
    Maximilian Probst Gutenberg\footnotemark[1] \\
    ETH Zurich \\
    \footnotesize{\texttt{maximilian.probst@inf.ethz.ch}}
}
\date{}

\begin{document}
\maketitle
\begin{abstract}
We present the first algorithms to efficiently maintain low-diameter decompositions and probabilistic tree embeddings with tight $O(\log n)$ approximations in partially dynamic graphs. Both algorithms achieve $m^{1+o(1)}$ expected total update time and $\widetilde{O}(n)$ expected total recourse, and succeed with high probability against an oblivious adversary.\footnote{Here, $n$ is the number of vertices and $m$ is the number of edges present initially or inserted during the update sequence. We assume polynomially bounded positive integer edge weights and that the input graph remains connected throughout the update sequence.}

Our results rely on three technical ingredients of general interest:
\begin{enumerate}
    \item \textbf{Stability of exponential shifts:} We give a robust analysis of random-shift decompositions under partially dynamic updates. In particular, we show stability in that the expected number of cluster changes per vertex is polylogarithmic over the entire course of the algorithm. This establishes the first low-recourse tree embedding with tight approximation guarantees in partially dynamic graphs.

    \item \textbf{Dynamic blurry ball growing:}
    We then dynamize the blurry ball growing technique to implement these decompositions using partially dynamic approximate shortest-path computations. This turns the stability of exponential shifts into a fast algorithm for maintaining both tree embeddings and low-diameter decompositions.

    \item \textbf{Tight tree embeddings via exponential CKR:} We give the first proof that CKR partitions with independent, exponentially distributed radii yield tight tree embeddings. We use this variant because it is particularly amenable to dynamization, and we believe the proof is of independent interest.
\end{enumerate}

\end{abstract}
\pagebreak
\section{Introduction}
\label{sec:intro}

Probabilistic tree embeddings are a central tool in algorithm design: they approximate a graph's shortest-path metric by a distribution over tree metrics, allowing algorithms for trees to be transferred to general graphs at the cost of the approximation factor. This paradigm underlies approximation algorithms for buy-at-bulk network design~\cite{awerbuch1997buy} and group Steiner tree~\cite{garg2000polylogarithmic}, as well as many online algorithms~\cite{alon1995graph,bartal1996probabilistic,barta2020online}. Low-stretch spanning trees, which additionally require the tree to be a subgraph of the input graph, are fundamental to nearly-linear time Laplacian solvers~\cite{spielman2004nearly,koutis2014approaching,koutis2011nearly,kelner2013simple}. More recently, dynamically maintained low-stretch trees became a central primitive in the first almost-linear time algorithms for maximum flow and minimum-cost flow~\cite{chen2025maximum,van2023deterministic}, with recent implementations demonstrating practical potential~\cite{schatzle2026practical}.

While static tree embeddings have a mature theory, maintaining them as the graph changes remains much less understood. Previous efficient dynamic algorithms lose polylogarithmic or subpolynomial factors over the optimal approximation. We close this gap for graphs undergoing only edge insertions or only edge deletions: \textbf{we give the first algorithms that maintain tree embeddings with tight approximation in almost-linear total time and with $\tilde{O}(n)$ expected total recourse.}
\vspace{-1em}
\paragraph{Static tree embeddings.}
An \emph{$\alpha$-approximate probabilistic tree embedding} of a weighted graph $G=(V,E,w)$ is a distribution $\mathcal{T}$ over trees $T$ with $V\subseteq V(T)$ such that, for every $u,v\in V$,
\[
    \dist_T(u,v)\geq\dist_G(u,v)\quad\text{for every }T\in\operatorname{supp}(\mathcal{T}),
    \qquad
    \mathbb{E}_{T\sim\mathcal{T}}[\dist_T(u,v)]\leq\alpha\,\dist_G(u,v).
\]
The expectation is essential: every noncontracting tree embedding of the $n$-cycle stretches some pair by $\Omega(n)$~\cite{rabinovich1998lower}, whereas deleting a uniformly random edge gives expected stretch at most $2$.

Alon, Karp, Peleg, and West~\cite{alon1995graph} introduced probabilistic embeddings into spanning trees with approximation $2^{O(\sqrt{\log n\log\log n})}$. Bartal improved the approximation to $O(\log^2 n)$ and then $O(\log n\log\log n)$ in \cite{bartal1996probabilistic, bartal1998approximating}, and this line of research culminated in the celebrated FRT trees, named after the authors Fakcharoenphol, Rao, and Talwar~\cite{fakcharoenphol2003tight}, achieving $O(\log n)$ approximation, thereby matching the lower bound (see also~\cite{bartal2004graph}). FRT trees admit near-linear time construction~\cite{mendel2008fast} and efficient parallel and distributed implementations~\cite{blelloch2012parallel,khan2012efficient,friedrichs2016parallel,becker2024decentralized}. Recently, Kyng, Probst Gutenberg, and Rieder~\cite{kyng2025random} gave an alternative optimal construction based on random-shift decompositions, also with fast implementations in these models. For low-stretch spanning trees, the best known stretch is $O(\log n\log\log n)$~\cite{elkin2005lower,abraham2008nearly,abraham2012using,fletcher2026spanning,dorkofikis2026low}.
\vspace{-1em}
\paragraph{Low-diameter decompositions.}
The central building block of tree embeddings is a \emph{low-diameter decomposition (LDD)}. Given a diameter parameter $D>0$, an LDD with \emph{slack} $s$ is a random partition $\mathcal{C}$ of $V$ such that:
\begin{enumerate}
    \item with high probability, every cluster $C\in\mathcal{C}$ has weak diameter $\max_{x,y\in C}\dist_G(x,y)\leq D$;
    \item every pair $u,v\in V$ lies in distinct clusters with probability at most $s\,\dist_G(u,v)/D$.
\end{enumerate}
Every graph admits slack $O(\log n)$, and this is tight~\cite{bartal1996probabilistic}.

The two most popular algorithms to obtain tight tree embeddings are CKR partitions \cite{calinescu2005approximation} which were used in FRT trees and work by repeatedly carving a ball of random radius from vertices in random order. The second popular construction is the random-shift decomposition of Miller, Peng, and Xu (MPX)~\cite{miller2013parallel}. Each vertex $c$ independently samples an exponential shift $R_c$ of mean $D$, and each vertex $v$ joins the center minimizing $\dist_G(c,v)-R_c$. This gives strong diameter $O(D\log n)$ with high probability and separates an edge of length $w$ with probability $O(w/D)$; rescaling gives slack $O(\log n)$. The clustering can be computed by a single SSSP computation from a super-source connected to each center $c$ by an edge of length $\Delta-R_c$, where $\Delta\geq\max_c R_c$. This makes MPX particularly useful in parallel and distributed models~\cite{miller2013parallel,miller2015improved,becker2024decentralized}; see also~\cite{rozhovn2022deterministic} for deterministic LDDs. Using \emph{blurry ball growing}, Becker, Emek, and Lenzen~\cite{becker2019low,becker2024decentralized} showed how to replace exact SSSP by a small number of approximate SSSP computations.

Tree embeddings compute LDDs for scales $D=2^0,\ldots,2^L$ into a hierarchy, where $L=O(\log(n))$. But naively combining the $O(\log n)$ slack bounds across all scales results in $O(\log^2 n)$ total stretch. Both FRT and~\cite{kyng2025random} exploit finer properties of their decompositions to avoid this extra loss and obtain the tight $O(\log n)$ stretch. Preserving these properties under graph updates is a central challenge in our work.
\vspace{-1em}
\paragraph{Online and dynamic tree embeddings.}
In a dynamic graph, the goal is to maintain an embedding with little update time and few changes to the maintained object, called its \emph{recourse}. We study \emph{partially dynamic} graphs: edge insertions only (\emph{incremental}) or edge deletions only (\emph{decremental}). Throughout, we assume an oblivious adversary, which fixes the update sequence independently of the algorithm's randomness.

The online model of~\cite{indyk2010online} instead requires arriving vertices to be embedded irrevocably (this is a strictly easier model than edge insertions). This restriction forces approximation $\tilde{\Omega}(\min\{n,\log n\log\Delta\})$, where $\Delta$ is the aspect ratio~\cite{indyk2010online,barta2020online}. Thus, recourse is necessary to achieve tight approximation guarantees. Allowing the tree embedding to decrease edge weights, an algorithm was given that achieves $O(\log^2 n)$ approximation~\cite{coester2026online}.

For graphs undergoing edge insertions and deletions, Forster and Goranci~\cite{forster2019dynamic} maintained low-stretch spanning trees with average stretch $n^{o(1)}$ and update time $n^{1/2+o(1)}$, using a dynamic hierarchy of random-shift decompositions. Chechik and Zhang~\cite{chechik2020dynamic} improved the update time to $n^{o(1)}$. For probabilistic tree embeddings, Forster, Goranci, and Henzinger~\cite{forster2021dynamic} obtained expected stretch $O(\log^4 n)$ with update time $m^{1/2+o(1)}$, or stretch and update time $n^{o(1)}$. Their main building block is a decremental LDD combining Bartal's ball growing~\cite{bartal1996probabilistic} with the pruning framework of~\cite{chechik2020dynamic}.

All of these algorithms rely on reductions to the decremental setting, and then implement an algorithm for decremental graphs in one of two ways. \emph{Contraction-based} approaches~\cite{forster2019dynamic,chen2025maximum} repeatedly contract clusters and recurse, compounding approximation losses across levels. \emph{Decomposition-based} approaches~\cite{chechik2020dynamic,forster2021dynamic} maintain LDD decompositions at different scales, but their recursive refinement of clusters incurs an additional logarithmic loss in the LDD slack (see also~\cite{bernstein2020near}). Thus, previous techniques do not provide tight approximation efficiently, even in partially dynamic graphs.\footnote{To the best of our knowledge, no previous algorithm maintains an $O(\log^{3-\Omega(1)} n)$-approximate probabilistic tree embedding in partially dynamic graphs in total time $m^{2-\Omega(1)}$. Previous partially dynamic LDDs with slack $O(\log n)$, obtained using Even--Shiloach trees~\cite{forster2019dynamic}, have running time that depends on the diameter parameter.} Even the existence of tight approximations with low recourse has remained open. We therefore ask:
\vspace{-.5em}
\begin{center}
    \textit{Can tree embeddings and LDDs with tight approximation be maintained\\ efficiently and with low recourse in partially dynamic graphs?}
\end{center}\vspace{-1.5em}

\paragraph{Related Work.} We discuss related work and various applications in \Cref{sec:intro-related}.

\subsection{Our Contribution}

We answer this question affirmatively for both incremental and decremental graphs. We give the first algorithms to maintain LDDs and tree embeddings with tight approximation/slack guarantees, low recourse and fast update time.

\begin{theorem}[Partially Dynamic LDD]\label{thm:mainLDD}
    Given a weighted graph $G = (V,E,w)$ undergoing edge insertions or deletions, there is a randomized algorithm that maintains an LDD of $G$ with $O(\log{n})$ slack, $\tilde{O}(n)$ expected total recourse, and $m^{1+o(1)}$ expected total update time. The algorithm succeeds with high probability and works against an oblivious adversary.
\end{theorem}

\vspace{0pt}
\begin{theorem}[Partially Dynamic Tree Embedding]\label{thm:mainTree}
    Given a weighted graph $G = (V,E,w)$ undergoing edge insertions or deletions, there is a randomized algorithm that maintains an $O(\log n)$-approximate probabilistic tree embedding with $\tilde{O}(n)$ expected total recourse and $m^{1+o(1)}$ expected total update time. The algorithm succeeds with high probability and works against an oblivious adversary.
\end{theorem}

We note that the subpolynomial overhead in runtime in both theorems arises from the use of partially dynamic SSSP data structures. An improvement in this line of work is likely to translate directly into faster runtime using our techniques.\footnote{For the decremental setting, we have to white-box current techniques for SSSP maintenance for technical reasons. Other than that, our techniques incur only polylogarithmic overhead.}

Both of our results are obtained via three novel technical ingredients: 1) a robust analysis of MPX in partially dynamic graphs, 2) dynamization of the blurry ball technique from \cite{becker2019low, becker2024decentralized}, and 3) we show that tight tree embeddings can be obtained from CKR partitions with exponentially distributed radii, which are more amenable to dynamization. We believe that these tools are of independent interest for the design of distance-related dynamic graph data structures. We give a brief description of these tools and the challenges in implementing them efficiently.

\subsection{Our Techniques}
\label{sec:intro-techniques}

\paragraph{Key tool \#1: Stability of exponential shifts.} To maintain LDDs with diameter parameter $D$, we show that MPX in partially dynamic graphs has low recourse: clusters are determined by the exponentially shifted distances $\dist_{G_t}(c, v) - R_c$. Our first insight is that such shifted distances are remarkably stable under partially dynamic updates. Fix a vertex $v$ and suppose that the distances from all centers to $v$ only increase over time, as is the case under deletions (insertions are handled by reversing time). We show that the center minimizing the shifted distance to $v$ changes only $O(\log n)$ times in expectation over the \emph{entire} update sequence. The proof is a short potential argument: by the memorylessness of the exponential distribution, the probability that the minimizer changes in a step equals $1/D$ times the expected increase of the minimum shifted distance, while the minimum increases by at most $\max_c R_c$ in total, which has expectation $D \cdot H_n$.

Our new analysis thus yields that the expected number of center changes per vertex $v$ is only polylogarithmic in expectation. This immediately translates to a low-recourse tree embedding. In contrast, the previous analysis from \cite{forster2019dynamic} can only bound the number of center changes by distance increases; thus, even on unweighted graphs, the previous best bound was $O(n)$.

\paragraph{Key tool \#2: Dynamizing blurry ball growing.} To translate the above stability arguments into fast algorithms, we then dynamize blurry ball growing~\cite{becker2019low}, which in the static setting achieves similar arguments via approximate SSSP computations. This is the key technical challenge tackled in this article and requires a host of new techniques to retain tight guarantees.

For incremental graphs, we implement each stage by a single incremental SSSP data structure, rooted at a virtual vertex that is connected by zero-length edges to the current output of the previous stage. Since both the graph and these source sets only grow, every operation is an insertion. To keep the total work almost-linear, the computation for each center runs on a \emph{local} graph that consists of the vertices that were ever nearly minimizing for this center, together with their incident edges; by the lifetime bound, all local graphs together have size $\tilde{O}(m)$. The output of such a local computation generally differs from any blurry ball grown in the full graph. We show, however, that it can be completed to a valid full-graph execution that induces \emph{exactly the same clustering}: every vertex that the completion adds to a ball is already covered by an earlier cluster. Consequently, the static analysis extends.

In decremental graphs, a new difficulty arises. As distances grow, a vertex can become relevant to a center for the first time, so the local graphs must add new vertices. But adding vertices can decrease distances, breaking the monotonicity of distances. We show that this problem can be overcome by careful arguments that allow us to add vertices without forcing distance decreases.

\paragraph{Key tool \#3: Tight tree embeddings via exponential CKR.}
We maintain an LDD independently at every scale $2^0, \ldots, 2^L$ and combine these LDDs into a tight tree embedding. Notably, the dynamic LDDs that we maintain in the previous step are a variant of the CKR partition~\cite{calinescu2005approximation}: we process the vertices in uniformly random order, each vertex grows a ball in the input graph whose radius is drawn independently from an exponential distribution, and every vertex joins the cluster of the first ball that contains it. In contrast, CKR uses a single random radius for all balls.

We show that 1) the robust recourse analysis from Key tool~\#1 extends to this technique and 2) we can obtain a tight tree embedding via such LDDs. For our analysis, we extend the arguments from \cite{kyng2025random} to show that across scales this results in only an $O(\log n)$ loss in approximation. While we use exponential CKR mostly because it is more amenable to dynamization, we believe that the new proofs are of independent interest.

\section{Technical Overview}

We next give an overview of our techniques. To achieve our overall goal, we develop three novel tools. In \Cref{subsec:stability}, we show that both MPX and exponential CKR yield LDDs with low recourse. Our central technical contribution is outlined in
\Cref{subsec:overviewBlurryBall} where we show that exponential CKR partitions can be dynamized efficiently by dynamizing the blurry ball growing technique. This requires great care and poses several technical challenges. Finally, in \Cref{subsec:tighttreeEmbeddings}, we show that exponential CKR partitions can be used to obtain tight tree embeddings.

\subsection{Stability of Exponential Shifts and Tree Embeddings}
\label{subsec:stability}
We start our overview by proving that LDDs, as maintained by the MPX algorithm, have low recourse. In \cite{kyng2025random} it was shown that such LDDs can be combined to obtain tight tree embeddings, and thus, our proof almost immediately yields that such tree embeddings can be maintained with low recourse.

\paragraph{Why MPX has low recourse.} Let us first briefly review the MPX algorithm: for a parameter $D$, the goal is to maintain an LDD with diameter $O(D \log n)$ and slack $O(\log n)$. To this end, \cite{miller2013parallel} suggested to assign each vertex $v$ an exponentially drawn headstart $R_v \sim \textsc{Exp}(1/D)$ and to then assign each vertex $x$ to the center $c$ that minimizes $\dist_G(c,x) - R_c$. The key idea in the MPX proof is to compare for each $x$ the best center $c$ to the second best center $c'$. Using the memoryless property of the exponential distribution, it is then shown that the gap between these candidate centers $(\dist_G(c',x) - R_{c'})- (\dist_G(c,x) - R_c)$ is stochastically lower bounded by $\textsc{Exp}(1/D)$. This can then be used to derive the desired separation probability.

Now suppose that the underlying graph is decremental. A vertex $x$ now changes its cluster only if it changes its center, causing one unit of recourse. Since headstarts are fixed, and distances are only increasing, this can only occur if the distance to the current center $c$ increases. But observe that each vertex $v$'s chance of becoming $x$'s center depends only on its distance to $x$ (which has to be compensated for by the headstart). Thus, vertices at roughly the same distance have roughly the same chance. Using obliviousness of the adversary, the adversary's best strategy is thus to pick some vertex that it suspects to be the current center and increase its distance to $x$. \textbf{But}, 1) the adversary has to pick half the vertices in a certain distance band until they pick the one that actually is the center, in expectation, and 2) because the expected gap to the second best candidate is of order $D$, it needs to move each of the suspected vertices by order $\Omega(D)$ away from $x$. These two facts then yield the low recourse bound.

\paragraph{Making the MPX proof precise.}  We next make this intuition precise and prove the following lemma. The proof below is more general; we instantiate it with distances $\dist_G(c, x)$ as $\alpha_c$ to derive the desired result. We finally note that one can get an analogous result for incremental graphs by reversing time.

\begin{lemma}\label{lem:mpx-recourse}
    Suppose that we have a predetermined sequence of vectors $\alpha^{(t)}=(\alpha^{(t)}_1,\alpha^{(t)}_2,\dots, \alpha^{(t)}_n)$, one for each time step $t \in [T]$. Additionally, suppose that for all $t \in [T],i \in [n]$, we have $\alpha_i^{(t)} \ge 0$, and that in each time step, exactly one variable is increased; that is, for all $t \in [T-1]$, we have $\alpha_i^{(t)} < \alpha_i^{(t+1)}$ for some $i \in [n]$ and $\alpha_j^{(t)} = \alpha_j^{(t+1)}$ for $j \neq i$. Now suppose that for each $i \in [n]$, we independently draw $R_i \sim \mathrm{Exp}(\lambda)$ for some parameter $\lambda > 0$ and define $\beta_i^{(t)}=\alpha_i^{(t)} - R_i$, $\beta_0^{(t)}=0$, and $I^{(t)} = \arg\min_{0\le i\le n} \beta_i^{(t)}$. Then,
    \begin{equation*}
        \mathbb{E}\left[\sum_{t \in [T-1]}\mathds{1}\left\{I^{(t+1)} \neq I^{(t)}\right\}\right] \le H_n.
    \end{equation*}
\end{lemma}
\begin{proof}
    We use the potential $\Phi^{(t)}=\min_{0\le i\le n} \beta_i^{(t)}$. Firstly, we have that for all $t \in [T]$, $
        -\max_{i\in[n]} R_i \le \Phi^{(t)} \le 0$.
    Now fix a time step $t \in [T-1]$, let $i$ be the index of the variable increased at that time step and denote by $h \coloneqq \alpha_i^{(t+1)} - \alpha_i^{(t)}$ the increase in the $i$-th variable. Additionally, fix the value of $R_j$ for all $j \in [n]\setminus\{i\}$ and let $\theta \coloneqq -\min_{0\le j\le n,\,j\neq i} \beta_j^{(t)} + \alpha_i^{(t)}$. Since $\beta_0^{(t)}=0$ and $\alpha_i^{(t)}\ge0$, we have $\theta\ge0$. Then, we have
    \begin{equation}\label{eq:change-probability}
        \mathbb{P}[I^{(t+1)} \neq I^{(t)}] = \mathbb{P}[\theta \le R_i \le \theta + h] = e^{-\lambda \theta}(1-e^{-\lambda h}),
    \end{equation}
    where the first equality holds because $I^{(t+1)} \neq I^{(t)}$ occurs precisely when $I^{(t)}=i$ and $I^{(t+1)}\neq i$, which occur exactly when $\theta \le R_i$ and $R_i \le \theta + h$ respectively, up to events of probability zero.
    Now let us examine the expected change in potential. We have
    \begin{equation}\label{eq:potential-change}
        \mathbb{E}[\Phi^{(t+1)}-\Phi^{(t)}] = \int_{s=0}^h\mathbb{P}[R_i \ge \theta+s]\,\mathrm{d}s
        =\int_{s=0}^h e^{-\lambda(s+\theta)}\,\mathrm{d}s
        =\frac{e^{-\lambda \theta}}{\lambda}(1-e^{-\lambda h}).
    \end{equation}
     Combining \eqref{eq:change-probability} and \eqref{eq:potential-change}, and averaging over fixed radii, yields $\mathbb{P}[I^{(t+1)} \neq I^{(t)}] = \lambda \cdot \mathbb{E}[\Phi^{(t+1)}-\Phi^{(t)}]$. Summing over the time steps then yields
    \begin{align*}
        \sum_{t \in [T-1]} \mathbb{P}[I^{(t+1)} \neq I^{(t)}] = \lambda \cdot \sum_{t \in [T-1]}\mathbb{E}[\Phi^{(t+1)}-\Phi^{(t)}] = \lambda \cdot (\mathbb{E}[\Phi^{(T)}]-\mathbb{E}[\Phi^{(1)}])\le \lambda \cdot \mathbb{E}[\max_{i\in[n]} R_i]= H_n,
    \end{align*}
    where the final equality is a standard fact about exponential order statistics and $H_n$ is the $n$-th harmonic number.
\end{proof}

\paragraph{Stability of Exponential CKR.} While MPX is the most famous framework to maintain LDDs (making the stability proofs particularly interesting), in this article, we henceforth focus on exponential CKR, which is more amenable to dynamization, as discussed later. While exponential CKR was not known to yield tight tree embeddings, we show in \Cref{subsec:tighttreeEmbeddings} that this is indeed the case.

We next briefly review the proposed algorithm before giving some intuition on why it should also be stable. Pseudo-code of the algorithm is given below.

\vspace{0.5em}
\begin{algorithm}[H]
\caption{\textsc{ExponentialCKR}$(G,D)$}
\label{alg:exp-ckr}
Draw a uniformly random permutation of the vertices $\pi:[n]\to V$\;
\For{$i=1$ \KwTo $n$}{
    Draw $R_i\sim\mathrm{Exp}(1/D)$\;
    $C_i\gets  B_G(\pi(i),R_i)\setminus\bigcup_{j <i}C_j$\;
}
\Return{$\{C_i\}_i$}\;
\end{algorithm}
\vspace{0.5em}

Notice the three crucial components of the algorithm:
\begin{enumerate}
    \item  centers are chosen in uniformly random order,
    \item the radii are taken to be exponentially distributed,
    \item each new cluster is formed by growing a ball in the \emph{original} graph $G$ and then removing all previously assigned vertices. To each vertex $v \in C_i$ we assign the center $\operatorname{Center}(v)=\pi(i)$.
\end{enumerate}
We name this algorithm exponential CKR as it is different from the famous CKR algorithm from \cite{calinescu2005approximation} only in that the radii are chosen to be exponentially distributed instead of uniform.

It is easy to see that the output of \textsc{ExponentialCKR} is an LDD. The separation probability guarantee follows from the memorylessness of the exponential distribution. The weak diameter of each cluster is $O(D \log{n})$ with high probability from the tail of the exponential distribution and a union bound.

Finally, for the stability of this algorithm, the proof techniques of \Cref{lem:mpx-recourse} can be used again: the exponential distribution now ensures that the radius of a ball containing $v$ exceeds the distance to $v$ by $D$ on average, and thus, again considering all choices of centers, one can establish an argument that at least half the potential centers at a given distance need to move by $\Omega(D)$ before we expect the actual center of vertex $v$ to move too far away. Making this claim precise requires some more technical care and is explained in \Cref{sec:recourse}.

\subsection{Dynamizing Blurry Ball Growing}
\label{subsec:overviewBlurryBall}

We next describe the new techniques developed to turn the above low recourse guarantees into fast algorithms. This requires, in particular, working with approximate distances, which in turn makes it necessary to dynamize the popular blurry ball growing technique from \cite{becker2019low}. This poses the central challenge that we overcome in this article. We first describe our framework in the sequential setting, then explain our implementation for the incremental setting, and finally show how to overcome some additional challenges that arise in the decremental setting only.

\paragraph{Our Framework via Blurry Ball Growing.}
The algorithms above rely on exact distances, but as discussed in \Cref{sec:intro-related}, maintaining exact distances in partially dynamic graphs is conditionally hard. Hence, to design a dynamic algorithm, we first need to remove our reliance on exact SSSP computations. The main challenge is to recover the separation probability guarantee, which may fail when exact balls are replaced by approximate ones. The key tool is the blurry ball growing technique developed in \cite{becker2019low}:
\begin{theorem}[\cite{becker2019low}] \label{thm:blur}
    Let $\alpha=1/(2\log n)$. Given a set $X \subseteq V$, there is a routine $\textup{\textsc{Blur}}(G,\sigma,X)$ that computes a superset $U$ of $X$ using $O(\log{n})$ calls to a $(1+\alpha^2)$-approximate SSSP algorithm such that
\begin{enumerate}
    \item For every edge $e\in E$,
    $\mathbb P\left[e\in E(U,V\setminus U)\right]
    =O\left(\frac{w(e)}{\sigma}\right)$.

    \item Every vertex $v\in U$ satisfies
    $d_G(X,v)\leq \frac{\sigma}{1-\alpha}$.
\end{enumerate}
\end{theorem}

The \textsc{Blur} routine allows us to replace a set $X$ by a superset within distance at most $2\sigma$ of $X$ whose boundary cuts every edge $e$ with probability $O(w(e)/\sigma)$. We propose \Cref{alg:blurry-exp-ckr}, which adapts \Cref{alg:exp-ckr} by applying the blur routine to each initial approximate ball. The resulting algorithm uses only approximate SSSP computations. In \Cref{sec:static}, we show that this restores the separation probability guarantee and that a hierarchy of the resulting LDDs yields tree embeddings with $O(\log n)$ expected stretch; we outline this analysis in \Cref{subsec:tighttreeEmbeddings}.

 \vspace{0.5em}
\begin{algorithm}[H]
\SetNlSty{textbf}{\color{black}}{}
\caption{\textsc{BlurryExponentialCKR}$(G,D)$}
\label{alg:blurry-exp-ckr}
Draw a uniformly random permutation of the vertices $\pi:[n]\to V$\;
\For{$i=1$ \KwTo $n$}{
    Draw $R_i\sim\mathrm{Exp}(1/D)$\;
    {\color{blue} Compute $X_i$ such that
    $B_G(\pi(i),\max\{0,R_i-D/100\})\subseteq X_i\subseteq B_G(\pi(i),R_i)$\;}
    {\color{blue}$U_i\gets\textsc{Blur}(G,D/20,X_i)$\;}
    $C_i\gets U_i\setminus\bigcup_{j <i}C_j$\;
}
\Return{$\{C_i\}_i$}\;
\end{algorithm}
\vspace{0.5em}

\paragraph{Fast Implementation in the Static Setting.}
We now argue that exponential CKR partitions can be computed efficiently in the static setting. The naive implementation of \Cref{alg:exp-ckr} computes a ball in the original graph in each iteration, which can have up to quadratic total cost: For example, for $D=\diam(G)$, the ball search in each iteration explores every vertex. This issue was first addressed in \cite{mendel2008fast}, where the authors provide a near-linear time implementation of \textsc{CKR} partitions. The idea is that in each iteration $i$, we can ignore vertices that are guaranteed to be contained in a previous ball.

We now make this intuition precise for exponential CKR partitions. A vertex $v$ is contained in the $i$-th ball $B_G(\pi(i),R_i)$ precisely if $\dist_G(\pi(i),v)\le R_i$. Defining the shifted distance $\rho_i(v)\coloneqq\dist_G(\pi(i),v)-R_i$, this condition becomes $\rho_i(v)\le0$. Now, let $\mu_s(v)\coloneqq\min\{0,\min_{j\le s}\rho_j(v)\}$ be the prefix minimum of the shifted distances over the first $s$ centers. If $\rho_i(v)>\mu_{i-1}(v)$, we can ignore $v$ completely in iteration $i$: either $\rho_i(v)>0$, so $v$ is not in the $i$-th ball, or $\mu_{i-1}(v)<0$, so $v$ is already contained in an earlier ball. It turns out that the total computation cost after this modification is small. Indeed, for a fixed vertex $v$, since $\pi$ is uniformly random, it satisfies $\rho_i(v)\le\mu_{i-1}(v)$ with probability at most $1/i$, and hence that vertex is only explored in $O(\log n)$ iterations in expectation. Moreover, the distances of the relevant vertices can be computed while ignoring all other vertices: since $\mu_{i-1}$ is $1$-Lipschitz in the graph distances,\footnote{Recall that a function $f$ is $1$-Lipschitz in the graph distances $d_G$, if $|f(u) - f(v)| \leq d_G(u,v)$ for all $u,v\in V$.} every vertex on a shortest path from $\pi(i)$ to a relevant vertex is relevant as well. Thus, the subpath property of such shortest paths is preserved. Note that this analysis does not rely on any insights about the exponential distribution; they are just as valid for CKR with uniform radii.

\paragraph{Maintaining Exponential CKR in the Incremental Setting.}

It is not immediately clear how to apply the ideas of the previous paragraph to the incremental setting. In particular, due to the errors of the approximate SSSP computations and of blur, $\rho_i(v)>\mu_{i-1}(v)$ no longer means that we can ignore $v$ in iteration $i$. We resolve this by relaxing the condition: our incremental algorithm considers all vertices with
\begin{equation}\label{eq:relaxed-condition}
    \rho_i(v)\le\mu_{i-1}(v)+D.
\end{equation}
If the approximate SSSP computations have additive error at most $D/20$ and blur grows each ball by at most $D/20$, then only vertices with $\rho_i(v)\le D/10$ can end up in the $i$-th blurred ball. A vertex with $\rho_i(v)\le D/10$ that violates the relaxed condition satisfies $\mu_{i-1}(v)<-9D/10$, so it lies deep inside an earlier ball and is claimed by an earlier cluster despite all errors. Hence, it suffices to consider the vertices that satisfy the relaxed condition.

However, the relaxed condition enlarges the sets of considered vertices, and it is not clear a priori that their total size remains small. \textbf{It is here that we exploit that we have chosen radii via the exponential distribution:} Fix the radii of all centers other than $i$. Then $v$ satisfies the relaxed condition for center $i$ exactly when $R_i$ exceeds some threshold $\tau$. The condition without the slack holds exactly when $R_i$ exceeds $\tau+D$. Since $R_i\sim\mathrm{Exp}(1/D)$, we have $\Pr[R_i\ge\tau]\le e\cdot\Pr[R_i\ge\tau+D]$, so the slack costs at most a factor of $e$ in the probability that center $i$ considers $v$. In fact, combining this argument with \Cref{lem:mpx-recourse} bounds the number of pairs $(i,v)$ such that center $i$ ever considers $v$ over the entire update sequence: in expectation, each vertex is ever considered by only $O(\log^2 n)$ centers. This bounds both the recourse, since a vertex can only join the cluster of a center that considers it, and the total work.

We now describe a data structure that maintains the LDD of \Cref{alg:blurry-exp-ckr} under edge insertions. For each center $\pi(i)$, we maintain a candidate set $S_i$, a growing subset of the vertices that ever satisfied~\eqref{eq:relaxed-condition}. We do this by maintaining an incremental approximate SSSP data structure from $\pi(i)$ on the graph consisting of $S_i$, its neighbors, and all edges incident to $S_i$. We add a neighbor of $S_i$ into $S_i$ as soon as its approximate shifted distance satisfies~\eqref{eq:relaxed-condition}. Vertices are never removed from $S_i$, even if they later violate (3), since removals would require deletions from the SSSP data structure. We use the same data structure to maintain the initial set $X_{i,0} \subseteq S_i$, which consists of the vertices of $S_i$ with approximate shifted distance at most $0$. Then, we run a blur data structure on $G[S_i]$ with initial set $X_{i,0}$. Since $S_i$ and $X_{i,0}$ grow monotonically, this data structure only needs to handle vertex and edge insertions and insertions into its initial set; we describe such a data structure in the next paragraph. Finally, each vertex is assigned to the first center whose blurred set contains it.

\paragraph{Incremental Blur.}
The last remaining component of our incremental LDD algorithm is a dynamic implementation of \textsc{Blur}. Let us first present the \textsc{Blur} routine from \cite{becker2019low}. It follows from their analysis that the output of this process satisfies the guarantees of \Cref{thm:blur}.

\vspace{0.5em}
\begin{algorithm}[H]
\caption{\textsc{Blur}$(G,\sigma,X_0)$}
\label{alg:blur}
$\alpha = \frac{1}{2\log{n}}$\;
$K \gets
\left\lfloor
\frac{\log \sigma}{\log (1/\alpha)}
\right\rfloor+1$\;
\For{$k=1$ \KwTo $K$}{
    Draw $r_k\sim\operatorname{Unif}[0,\alpha^{k-1}\sigma]$\;
    Compute $X_k$ such that
$B_G(X_{k-1},\frac{r_k}{1+\alpha^2})
\subseteq X_k\subseteq B_G(X_{k-1},r_k)$\;
}
\Return{$X_K$}\;
\end{algorithm}
\vspace{0.5em}

It is clear that we can compute the sequence $X_0 \subseteq X_1 \subseteq \dots \subseteq X_K$ using few calls to $(1+\alpha^2)$-approximate SSSP. We claim that it is possible to maintain this sequence in a graph undergoing vertex and edge insertions for an input set $X_0$ that is monotonically increasing, using few incremental SSSP data structures. In particular, we show that we can maintain each $X_k$ using a single approximate SSSP data structure such that $X_k$ is monotonically increasing. We do this by maintaining approximate distances on an auxiliary graph $G_k$ from an additional source node $s_k$ that is connected to every vertex of $X_{k-1}$ with a zero-weight edge. This way, we can model insertions into the set $X_{k-1}$ by adding a zero-weight edge from $s_k$ to the newly inserted vertex. We can also process vertex and edge insertions to $G$ by adding the corresponding vertex or edge to our auxiliary graph. Thus, we can maintain approximate distances from $X_{k-1}$ to any $v \in V(G)$, and we let $X_k$ be the set of vertices with distance estimate at most $r_k$. Since the distance estimates assigned by an incremental SSSP algorithm are monotonically decreasing, the set $X_k$ is also monotonically increasing, and it serves as the growing input set of stage $k+1$.

\paragraph{Maintaining Exponential CKR in the Decremental Setting.}
\label{subsubsec:decr}
In decremental graphs, the candidate sets $S_i$ still grow over time, so the local graphs on which we compute distances receive vertex insertions while $G$ receives edge deletions.
For example, a vertex $\pi(j)$ preceding $\pi(i)$ might have its distance to $v$ increased and as a result $v$ may now satisfy~\eqref{eq:relaxed-condition}. However, adding vertices to $S_i$ can decrease distances in $G[S_i]$ by providing new connections. We therefore cannot run a decremental SSSP data structure on $G[S_i]$ as a black box.

Instead, we white-box the decremental SSSP data structure
from~\cite{henzinger2018decremental}. Their algorithm maintains a hopset
graph, which is the input graph $G$ augmented with extra edges. The hopset
graph undergoes both edge insertions and deletions and has the property that
a monotone Even--Shiloach (MES) process on it from any root maintains
approximate distances in $G$ up to a fixed depth. The MES process is efficient
because it never decreases distance estimates, even though the hopset graph
gains edges.

As in the incremental setting, center $\pi(i)$ should ignore all vertices that
violate the relaxed condition~\eqref{eq:relaxed-condition}. This is the same
as adding a \emph{cap edge} from $\pi(i)$ to every vertex $v$ of weight
$g(v) = R_i + \mu_{i-1}(v) + D$, running SSSP from $\pi(i)$, and ignoring the
vertices that are reached only through their cap edge. We implement this by adding the cap edges to the hopset graph. By the hopset guarantees, the label of $v$ is
then approximately $\min\{\dist_G(\pi(i),v),g(v)\}$, and we only store labels explicitly
for the candidate set $S_i$ of vertices whose label is below their cap. For
the initial approximate ball of \Cref{alg:blurry-exp-ckr}, we let $X_{i,0}$
be the set of vertices with label at most $R_i$. However, $X_{i,0}$ may not
satisfy the approximation requirements of \Cref{alg:blurry-exp-ckr}: a vertex
with cap at most $R_i$ can be in $X_{i,0}$ even though its actual distance
from $\pi(i)$ is very large. The key fact is that such vertices satisfy
$\mu_{i-1}(v)\le-D$; that is, they lie deep inside the ball of an earlier
center, so they are claimed by an earlier cluster and their membership in
$X_{i,0}$ does not matter.

When a vertex joins $S_i$, we would like to set its label to its cap for free, without recomputing any distances. We have to ensure that the vertices outside $S_i$ really sit at their caps: Indeed, since the caps are $1$-Lipschitz in graph distances, a vertex $u$ at its cap $g(u)$ can never offer a neighbor $v$ a label below $g(v)$. Hence, adding vertices to $S_i$ never changes any label. Finally, as in the incremental setting, every vertex that joins $S_i$ satisfies \eqref{eq:relaxed-condition} at that time, which bounds the recourse and the total work.

In the actual algorithm, we only have approximations to the values $\mu$, so the caps are only $1$-Lipschitz up to a small additive error. This introduces some technical difficulties, which we resolve by slightly inflating the weights of the hopset graphs so that they absorb this error.

Blur poses the same problem, since its stages would run SSSP data structures on $G[S_i]$, which receives vertex insertions. We handle every blur stage in the same way: stage $k$ runs an MES process from $X_{i,k-1}$ with cap edges, on a hopset graph whose precision matches the radius $r_k$, restricted to the same candidate set $S_i$. The caps are chosen such that every vertex that a genuine blur computation would not include still lies deep inside a previous cluster.

\subsection{Tight Tree Embeddings via Exponential CKR}
\label{subsec:tighttreeEmbeddings}

It remains to prove that exponential CKR partitions indeed yield tight tree embeddings. Here, we describe our proof for the static algorithm using exact SSSP computations; the same ideas extend to approximate balls with blur.

We first observe that exponential radii give essentially the same separation argument as MPX. Fix a scale $D$ and an edge $e=(u,v)$, and consider the first ball containing at least one endpoint. Once its radius reaches the nearer endpoint, memorylessness implies that the probability of missing the other is at most $1-e^{-w(e)/D}\leq w(e)/D$. Thus, $e$ is separated with probability $O(w(e)/D)$.

To obtain a tight tree embedding, the remaining issue is to show that each vertex's distance to its center, measured in units of the scale, is constant on average across scales. Let $\mathcal C_\ell$ be the partition at scale $2^\ell$, for $0\leq \ell\leq L=O(\log n)$. Write $A_\ell(e)$ for the event that $e$ is separated in some $\mathcal C_{\ell'}$ with $\ell'\geq \ell-1$. The tree formed from the common refinements of these partitions satisfies
\begin{equation}\label{eq:distanceBoundTreeEmbedding}
  \dist_T(u,v)\leq
  2\sum_{\ell=1}^{L}\ind_{A_\ell(e)}
  \sum_{z\in\{u,v\}}\dist_G\bigl(z,\Center_\ell(z)\bigr).
\end{equation}
Coarser separations force the tree path to climb through finer levels; the shift by one accounts for edges joining consecutive levels. A geometric sum gives $\mathbb P[A_\ell(e)]=O(w(e)/2^\ell)$, suggesting that we should prove
\[
  \mathbb E\!\left[\sum_{\ell=1}^{L}
  \frac{\dist_G(z,\Center_\ell(z))}{2^\ell}\right]=O(\log n).
\]

\begin{figure}[ht]
\centering
\begingroup
\definecolor{ckrTeal}{HTML}{237A83}
\definecolor{ckrAmber}{HTML}{B96124}
\definecolor{ckrInk}{HTML}{35434D}
\resizebox{\linewidth}{!}{\begin{tikzpicture}[x=1cm,y=1cm,>=stealth,font=\small]
  \node[anchor=west,ckrAmber] at (0,3.0)
    {Far centers: $\Pr[\text{reach }z]\approx 1/\sqrt n$};
  \node[anchor=east,ckrTeal] at (15.5,3.0)
    {Near centers: $\Pr[\text{reach }z]\geq 1/e$};
  \fill[ckrAmber!7] (1.0,1.82) circle (0.78);
  \filldraw[fill=ckrTeal!7,draw=ckrTeal!45,rounded corners=5pt]
    (11.05,1.47) rectangle (15.45,2.20);
  \foreach \i in {0,...,7} {
    \coordinate (q\i) at ({1.0+0.72*cos(45*\i)},{1.82+0.72*sin(45*\i)});
  }
  \foreach \i in {0,...,7} {
    \foreach \j in {0,...,7} {
      \ifnum\i<\j\relax
        \draw[ckrAmber!50,line width=0.35pt] (q\i)--(q\j);
      \fi
    }
  }
  \draw[ckrInk,line width=0.8pt] (q0)--(5.32,1.82);
  \draw[ckrInk,densely dotted,line width=1pt] (5.32,1.82)--(7.32,1.82);
  \draw[ckrInk,line width=0.8pt] (7.32,1.82)--(15.12,1.82);
  \foreach \x in {2.32,2.92,3.52,4.12,4.72,5.32,7.32,7.92,8.52,9.12,9.72,10.32,10.92}
    {\fill[ckrInk] (\x,1.82) circle (1.9pt);}
  \foreach \x in {11.52,12.12,12.72,13.32,13.92,14.52}
    {\fill[ckrTeal] (\x,1.82) circle (1.9pt);}
  \foreach \i in {0,...,7} {\fill[ckrAmber] (q\i) circle (2pt);}
  \fill[ckrTeal] (15.12,1.82) circle (3pt);
  \node[above,ckrTeal,font=\normalsize] at (15.12,1.89) {$z$};
  \node[ckrAmber,font=\normalsize] at (1.0,0.77) {$K_N$};
  \node[ckrInk] at (7.0,2.38) {path};
  \draw[<->,ckrTeal,line width=0.7pt] (11.12,1.03)--
    node[fill=white,inner sep=2pt] {$D$} (15.12,1.03);
  \draw[<->,ckrInk,line width=0.6pt] (1.72,0.30)--
    node[fill=white,inner sep=3pt] {$a=\tfrac12D\ln n$} (15.12,0.30);
\end{tikzpicture}}
\endgroup
\caption{The clique supplies many far centers, each much less likely to reach $z$ than a near center. To compete, the far centers need roughly $\sqrt n$ times as many candidates. The resulting large increase in ball size can only be charged once. The drawing is schematic.}
\label{fig:ckr-growth-scales}
\end{figure}
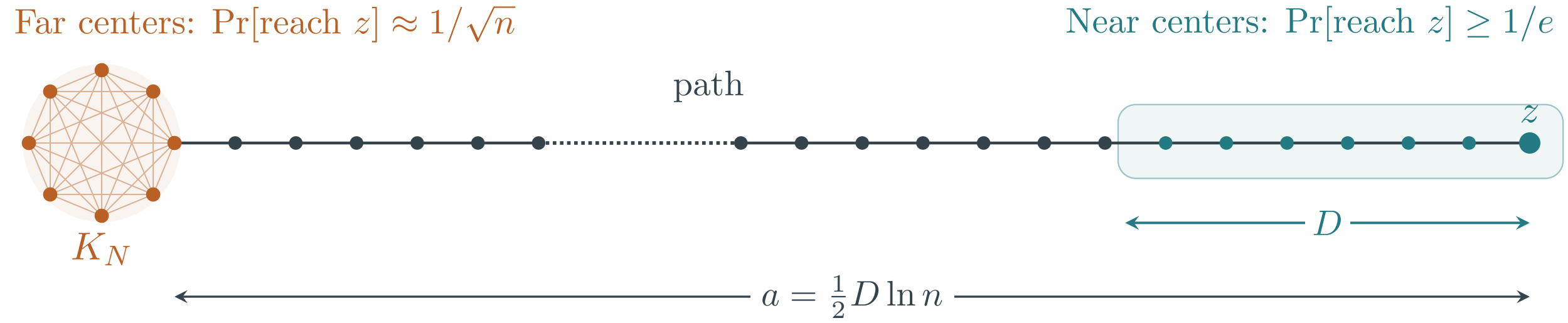

We obtain this bound by building on the intuition from~\cite{kyng2025random}: a large expected distance to the center must be paid for by rapid growth of balls around $z$. To see why, consider the clique-and-path example in \Cref{fig:ckr-growth-scales}, with the clique at distance $a=\tfrac12D\ln n$ from $z$. For a center at distance at least $a$, the probability that its ball contains $z$ is at most
\[
  \mathbb P[R\geq a]=e^{-a/D}
  =e^{-\frac12\ln n}=\frac{1}{\sqrt n}.
\]
In contrast, the ball of a center within distance $D$ contains $z$ with probability at least $1/e$. Since the processing order is uniformly random, the distant centers need roughly $\sqrt n$ times as many candidates to compete with the nearby centers. This explains why an expected distance-to-center of order $D\log n$ requires a polynomial increase in the number of vertices encountered as the ball around $z$ grows.

But such polynomial growth can occur only a constant number of times: a nested ball cannot grow beyond $n$ vertices. The proof makes this precise by choosing nested balls whose substantial radius increases are paid for by multiplicative growth in their sizes. Once an increase has been charged, doubling the scale halves its contribution to the normalized radius. The logarithmic growth telescopes to $O(\log n)$, and the inherited contributions sum geometrically. Together with a constant allowance per scale, this yields the desired bound.

The final challenge is that bounding the expected distance to the center does not by itself suffice: in~\eqref{eq:distanceBoundTreeEmbedding}, separation and center distance are correlated, and one needs to bound the expectation \textbf{conditioned} on the event that the endpoints of the edge are separated. Independence only applies to interactions between different scales. At the same scale, we therefore need to control the \emph{joint} expectation of center distance and separation, charging it to the same growth bound. This requires some technical care with memorylessness and second moments.

\section{Preliminaries}
We work with an undirected input graph $G=(V,E,w)$ with weight function $w : E \to [1,W]$ where we assume that weights are integral and polynomially bounded. We assume that the input graph remains connected throughout the update sequence.

We define the ball around a vertex $v$ with radius $R$ as
$B_G(v,R) \coloneqq \{u\in V:\dist_G(v,u)\le R\}$.
We define the ball around a set of vertices $X\subseteq V$ similarly as $B_G(X,R) \coloneqq \{u\in V:\dist_G(X,u)\le R\}.$

For sets $A,B\subseteq V$, define
$E(A, B)
\coloneqq
\bigl\{
 (u,v) \in E \,\mid\, u \in A, v \in B
\bigr\}.$
Thus, $E(A,V)$ is the set of edges incident to a vertex in $A$. If $\mathcal C = \{C_1,C_2,\dots\}$ is a partition of $V$, we denote by $\delta (\mathcal C)$ the set of edges whose endpoints are in different parts.

\paragraph{Partially Dynamic SSSP}
Our algorithms use the following guarantees for partially dynamic
approximate SSSP.

\begin{theorem}[\cite{bernstein2021deterministic}, \cite{liu2025incremental}]\label{thm:partially-dynamic-sssp}
Let $G^{(t)}$ be an undirected graph on $n$ vertices with polynomially
bounded positive integer edge lengths, undergoing only insertions
or only deletions. Let $m \ge n$ be the total number of edges present initially or
inserted later, and set $\varepsilon_{\mathrm{SSSP}}=2^{-\Theta((\log m)^{3/4})}$.

For any fixed source $s$, a deterministic algorithm maintains
\[
 d_{G^{(t)}}(s,v)\le\widetilde d_t(v)
 \le(1+\varepsilon_{\mathrm{SSSP}})d_{G^{(t)}}(s,v).
\]
Estimates are nonincreasing under insertions and nondecreasing
under deletions. Initialization, updates, and reporting all
changed estimates take total time $m^{1+o(1)}$. Edges incident to the source $s$ may have length zero.
\end{theorem}

\section{Tight Tree Embeddings Using Exponential CKR}
\label{sec:static}

We show that \Cref{alg:blurry-exp-ckr} outputs an LDD.
We then use these decompositions at geometrically increasing scales
to construct a probabilistic tree embedding with $O(\log n)$
expected stretch. Formally, let $L \coloneqq \lceil \log_2(nW) \rceil$, so that all distances in $G$ are below $2^L$. Let $\mathcal C_0 = \{\{v\} \mid v \in V\}$ with $\mathrm{Center}_0(v) = v$, let $\mathcal C_L = \{V\}$ with $\mathrm{Center}_L(v) = c^\star$ for an arbitrary fixed vertex $c^\star$, and let $\mathcal C_\ell$ for $0 < \ell < L$ be computed by \Cref{alg:blurry-exp-ckr} with parameter $D_\ell = 2^\ell$, independently for each level. We write $\mathcal C_\ell(v)$ for the cluster of $\mathcal C_\ell$ containing $v$.

Our analysis is organized around two events. In \Cref{sec:touch-cover}, we define when a center \emph{touches} and when it \emph{covers} a set of vertices, and we show that these events capture everything the analysis needs to know about the approximate balls. We then use them to bound the distance from each vertex to its center in \Cref{sec:dist-to-center}, and the probability that an edge is cut in \Cref{sec:separation}. Finally, \Cref{sec:tree-embedding} combines the two bounds into a tree embedding.

\subsection{Touching and Covering}
\label{sec:touch-cover}
Throughout this subsection, we fix a level $0 < \ell < L$ and write $D = D_\ell$. We introduce two events, \emph{touching} and \emph{covering}, which describe when a center \emph{can} and when it \emph{must} capture a set of vertices. Both events depend only on the radius of the center and not on the blur randomness, which enters our analysis only through the first guarantee of \Cref{thm:blur}.

\paragraph{Conventions.}
The radii are i.i.d.\ and independent of $\pi$. We may therefore attach a radius $R_w \sim \mathrm{Exp}(1/D)$ to every vertex $w \in V$ and use $R_{\pi(i)}$ in iteration~$i$; this does not change the distribution of the output. Accordingly, we write $X_w$ and $U_w$ for the initial set and the blurred set computed in the iteration in which $w$ is the center, and $u \prec_\pi w$ if $u$ precedes $w$ in $\pi$. When the permutation is fixed and iterations are indexed by position, we write $X_i \coloneqq X_{\pi(i)}$ and $U_i \coloneqq U_{\pi(i)}$. Each vertex $v$ is assigned to the first center whose blurred set contains it; we write $\Center(v)\coloneqq\pi(i)$, where $i$ is the smallest index with $v\in U_i$. This is well defined because $v \in X_v \subseteq U_v$. When referring to the level-$\ell$ LDD, we write $\mathrm{Center}_\ell(v)$.

The analysis uses only the following two containments. They hold for every $w \in V$ and every outcome of the blur randomness:
\begin{align}
  B_G\bigl(w, \max\{0, R_w - D/100\}\bigr) \;\subseteq\; X_w &\;\subseteq\; U_w,
  \label{eq:inner-containment}\\
  U_w \;\subseteq\; B_G(X_w, D/10) &\;\subseteq\; B_G(w, R_w + D/10).
  \label{eq:outer-containment}
\end{align}
The inner containment~\eqref{eq:inner-containment} is the requirement on $X_w$ in \Cref{alg:blurry-exp-ckr}. The outer containment~\eqref{eq:outer-containment} follows from the second guarantee of \Cref{thm:blur} with $\sigma = D/20$, since $\sigma/(1-\alpha) \leq D/10$, together with $X_w \subseteq B_G(w, R_w)$.

\paragraph{Touching and covering.}
For a vertex $w$ and a nonempty set $Z \subseteq V$, let $\dist_G(w, Z) \coloneqq \min_{z \in Z} \dist_G(w, z)$.

\begin{definition}[Touching and covering]
\label{def:touch-cover}
Let $w \in V$ be a center and let $Z \subseteq V$ be nonempty. We say that $w$ \emph{touches} $Z$ if the event
\[
  \mathcal E_{\mathrm{touch}}(w, Z) \coloneqq \bigl\{ R_w \geq \dist_G(w, Z) - D \bigr\}
\]
occurs, and that $w$ \emph{covers} $Z$ if the event
\[
  \mathcal E_{\mathrm{cover}}(w, Z) \coloneqq \bigl\{ R_w \geq \dist_G(w, Z) + D \bigr\}
\]
occurs.
\end{definition}

We use the definition for a single vertex $Z = \{v\}$, writing $\mathcal E_{\mathrm{touch}}(w, v)$ and $\mathcal E_{\mathrm{cover}}(w, v)$, and for the two endpoints of an edge $e$, writing $\mathcal E_{\mathrm{touch}}(w, e)$ and $\mathcal E_{\mathrm{cover}}(w, e)$.

Two features of the definition are used repeatedly. First, covering implies touching. Second, both events are determined by the single radius $R_w$, because $\dist_G(w, Z)$ depends only on the graph. Hence events belonging to distinct centers are independent, and all of them are independent of $\pi$.

\begin{claim}[Touching and covering]
\label{clm:touch-cover}
Let $Z \subseteq V$ be nonempty with $\dist_G(z, z') \leq D/2$ for all $z, z' \in Z$. Then for every $w \in V$ and every outcome of the blur randomness, the following hold.
\begin{enumerate}[label=(\roman*),leftmargin=*]
  \item \emph{Touching is necessary.} If $U_w \cap Z \neq \emptyset$, then $\mathcal E_{\mathrm{touch}}(w, Z)$ occurs.
  \item \emph{Covering is sufficient.} If $\mathcal E_{\mathrm{cover}}(w, Z)$ occurs, then $Z \subseteq X_w \subseteq U_w$.
  \item \emph{A touching center covers with constant probability.} Conditioned on $\pi$ and on all radii other than $R_w$,
  \[
    \mathbb P\bigl[\mathcal E_{\mathrm{cover}}(w, Z) \bigm| \mathcal E_{\mathrm{touch}}(w, Z)\bigr] \geq e^{-2}.
  \]
\end{enumerate}
\end{claim}

\begin{proof}
For (i), let $z \in U_w \cap Z$. By~\eqref{eq:outer-containment},
\[
  \dist_G(w, Z) \leq \dist_G(w, z) \leq R_w + D/10 < R_w + D.
\]

For (ii), choose $z_0 \in Z$ with $\dist_G(w, z_0) = \dist_G(w, Z)$. Since $w$ covers $Z$, every $z \in Z$ satisfies
\[
  \dist_G(w, z) \leq \dist_G(w, z_0) + \dist_G(z_0, z) \leq (R_w - D) + D/2 < R_w - D/100,
\]
so $z \in X_w$ by~\eqref{eq:inner-containment}.

For (iii), put $a \coloneqq \dist_G(w, Z)$, which is deterministic. Since $R_w$ is independent of $\pi$ and of all other radii, it suffices to bound the unconditional probability. If $a \geq D$, the memorylessness of the exponential distribution gives
\[
  \mathbb P[R_w \geq a + D \mid R_w \geq a - D] = e^{-2}.
\]
If $a < D$, then $\mathcal E_{\mathrm{touch}}(w, Z)$ occurs surely, and $\mathbb P[\mathcal E_{\mathrm{cover}}(w, Z)] = e^{-(a + D)/D} > e^{-2}$.
\end{proof}

\subsection{Distance to the Center}
\label{sec:dist-to-center}

We now bound the distance from a vertex to its center. Applied to a single vertex, \Cref{clm:touch-cover}(i) and (ii) give necessary conditions for being its center.

\begin{corollary}
\label{cor:center-necessary}
If $\mathrm{Center}_\ell(v) = w$, then the center $w$ touches $v$, and no center $u \prec_\pi w$ covers $v$.
\end{corollary}

\begin{proof}
Since $v \in U_w$, \Cref{clm:touch-cover}(i) shows that the center $w$ touches $v$. If some center $u \prec_\pi w$ covered $v$, then $v \in U_u$ by \Cref{clm:touch-cover}(ii), so $v$ would be assigned to $u$ or to an even earlier center, contradicting $\mathrm{Center}_\ell(v) = w$.
\end{proof}

\paragraph{The ball-growth profile.}
To turn \Cref{cor:center-necessary} into a distance bound, we weigh the number of potential centers at each distance from $v$ against the number of nearby centers that would have covered $v$ first. For this we use the ball-growth profile of~\cite{kyng2025random}. Fix a vertex $v$, set $r_0(v) \coloneqq 1$, and for $\ell \geq 1$ let
\begin{align}
  \Delta_\ell(v) &\coloneqq \max\Bigl\{ \xi \in \mathbb{Z}_{\geq 0} :
    \bigl|B_G\bigl(v, (r_{\ell-1}(v)/2 + \xi + 2)\, 2^{\ell}\bigr)\bigr|
    \geq e^{\xi/2}\, \bigl|B_G\bigl(v, r_{\ell-1}(v)\, 2^{\ell-1}\bigr)\bigr| \Bigr\},
    \label{eq:profile-delta}\\
  r_\ell(v) &\coloneqq r_{\ell-1}(v)/2 + \Delta_\ell(v) + 2.
    \label{eq:profile-r}
\end{align}
The maximum exists: $\xi = 0$ is feasible because $(r_{\ell-1}/2 + 2)\, 2^\ell \geq r_{\ell-1}\, 2^{\ell-1}$, and every ball has at most $n$ vertices. Intuitively, $r_\ell(v)$ is the radius, in units of $2^\ell$, up to which every extension of the ball around $v$ is paid for by an exponential increase in its number of vertices. The profile depends only on $G$ and $v$, not on the randomness of the algorithm. The following properties can be derived from the definitions.

\begin{claim}[Ball-growth profile~\cite{kyng2025random}]
\label{clm:profile}
For every vertex $v$, the following hold.
\begin{enumerate}[label=(\roman*),leftmargin=*]
  \item $\sum_{\ell = 0}^{L} r_\ell(v) = O(\log n)$.
  \item For every level $\ell \geq 1$ and every integer $h \geq 1$,
  \[
    \bigl|B_G\bigl(v, (r_\ell(v) + h)\, 2^{\ell}\bigr)\bigr| \leq e^{h/2}\, \bigl|B_G\bigl(v, r_\ell(v)\, 2^{\ell}\bigr)\bigr|.
  \]
\end{enumerate}
\end{claim}

\paragraph{The distance bound.}
By \Cref{cor:center-necessary}, the center of $v$ touches $v$ and none of the preceding centers covers $v$. The bound below takes the farthest center with this property, which yields an upper bound that depends neither on the approximate balls nor on the blur randomness.

\begin{lemma}[Distance to the center]
\label{lem:dist-to-center}
Fix a vertex $v$ and a level $0 < \ell < L$, and write $D = 2^\ell$. For every $w \in V$, let
\[
  \mathcal{Q}_w \coloneqq \mathcal E_{\mathrm{touch}}(w, v) \cap \bigcap_{u \prec_\pi w} \mathcal E_{\mathrm{cover}}(u, v)^c,
\]
and define
\[
  F_\ell(v) \coloneqq \max\bigl\{ \dist_G(v, w) : w \in V \text{ such that } \mathcal{Q}_w \text{ occurs} \bigr\}.
\]
Then $F_\ell(v)$ depends on the permutation and the radii at level $\ell$ only. Moreover, for every outcome of the blur randomness,
\begin{equation}
  \dist_G\bigl(v, \mathrm{Center}_\ell(v)\bigr) \leq F_\ell(v),
  \qquad
  \mathbb E\bigl[F_\ell(v)^2\bigr] = O\bigl(r_\ell(v)^2 D^2\bigr).
  \label{eq:center-envelope}
\end{equation}
In particular, $\mathbb E\bigl[\dist_G(v, \mathrm{Center}_\ell(v))\bigr] \leq \mathbb E[F_\ell(v)] = O(r_\ell(v)\, D)$.
\end{lemma}
\begin{proof}
Write $r_\ell\coloneqq r_\ell(v)$. Each event $\mathcal{Q}_w$ is determined by $\pi$ and the radii, and hence so is $F_\ell(v)$. By \Cref{cor:center-necessary}, $\mathcal{Q}_w$ occurs for $w = \mathrm{Center}_\ell(v)$, and the first inequality in~\eqref{eq:center-envelope} holds.

To bound the second moment, let $N \coloneqq |B_G(v, r_\ell D)| \geq 1$, and for every integer $k \geq 0$ consider the annulus
\[
  A_k \coloneqq B_G\bigl(v, (r_\ell + k + 1) D\bigr) \setminus B_G\bigl(v, (r_\ell + k) D\bigr).
\]
The annuli partition $V \setminus B_G(v, r_\ell D)$. We first bound the probability that a vertex in the $k$-th annulus can become the center of $v$. We show that
\begin{equation}
  \mathbb P[\mathcal{Q}_w] \leq \frac{e^{2-k}}{N+1}
  \qquad \text{for every $k \geq 0$ and every $w \in A_k$.}
  \label{eq:Qw-bound}
\end{equation}
Let $P_w \coloneqq \{u \in B_G(v, r_\ell D) : u \prec_\pi w\}$ be the centers preceding $w$ inside the ball of radius $r_\ell D$ around $v$. To bound the probability of $\mathcal{Q}_w$, we only use that the center $w$ touches $v$ and that no center of $P_w$ covers $v$, ignoring other centers preceding $w$. Conditioned on $\pi$, these events concern distinct radii and are therefore independent, so
\[
  \mathbb P[\mathcal{Q}_w \mid \pi] \leq \mathbb P\bigl[\mathcal E_{\mathrm{touch}}(w, v)\bigr] \prod_{u \in P_w} \mathbb P\bigl[\mathcal E_{\mathrm{cover}}(u, v)^c\bigr].
\]
Since $\dist_G(v, w) > (r_\ell + k) D$, the first factor satisfies
\[
  \mathbb P\bigl[\mathcal E_{\mathrm{touch}}(w, v)\bigr] = \mathbb P\bigl[R_w \geq \dist_G(v, w) - D\bigr] \leq e^{-(r_\ell + k - 1)}.
\]
Every $u \in P_w$ satisfies $\dist_G(u, v) \leq r_\ell D$, so
\[
  \mathbb P\bigl[\mathcal E_{\mathrm{cover}}(u, v)^c\bigr] = 1 - e^{-(\dist_G(u, v) + D)/D} \leq 1 - e^{-(r_\ell + 1)}.
\]
Finally, $\pi$ is uniformly random so the position of $w$ among the vertices of $B_G(v, r_\ell D) \cup \{w\}$ is uniform. Thus $|P_w|$ is uniform on $\{0, \dots, N\}$, and
\[
  \mathbb P[\mathcal{Q}_w]
  \leq \frac{e^{-(r_\ell + k - 1)}}{N + 1} \sum_{a = 0}^{N} \bigl(1 - e^{-(r_\ell+1)}\bigr)^a
  \leq \frac{e^{-(r_\ell + k - 1)} \cdot e^{r_\ell + 1}}{N + 1}
  = \frac{e^{2 - k}}{N + 1},
\]
which proves~\eqref{eq:Qw-bound}.

Since $\dist_G(v, w) \leq (r_\ell + k + 1)D$ for $w \in A_k$, we have
\[
  F_\ell(v)^2 \leq (r_\ell + 2)^2 D^2 + \sum_{k \geq 2}\, \sum_{w \in A_k} \ind_{\mathcal{Q}_w}\, (r_\ell + k + 1)^2 D^2.
\]
Taking expectations, applying~\eqref{eq:Qw-bound}, and using $|A_k|\le|B_G(v,(r_\ell+k+1)D)|\le e^{(k+1)/2}N$ by \Cref{clm:profile}(ii), we obtain
\begin{align*}
  \mathbb E\bigl[F_\ell(v)^2\bigr]
  &\leq (r_\ell + 2)^2 D^2 + \sum_{k \geq 2} e^{(k+1)/2} N \cdot \frac{e^{2-k}}{N+1} \cdot (r_\ell + k + 1)^2 D^2 \\
  &\leq (r_\ell + 2)^2 D^2 + e^{5/2} D^2 \sum_{k \geq 2} e^{-k/2} (r_\ell + k + 1)^2.
\end{align*}
The last sum is $O(r_\ell^2)$ because $r_\ell \geq 1$, so $\mathbb E[F_\ell(v)^2] = O(r_\ell^2 D^2)$. The bound on the first moment follows from Jensen's inequality.
\end{proof}

\subsection{Separation Probability}
\label{sec:separation}

\begin{lemma}[Weighted cut bound]\label{lem:weighted}
At every scale $D_\ell \geq 20$, for every edge $e=(u,v)$ and either endpoint $z\in\{u,v\}$,
\begin{align*}
 \mathbb{P}[\mathcal C_\ell(u)\ne\mathcal C_\ell(v)]&=O(w(e)/D_\ell),\\
 \E\!\left[
 \ind_{\{\mathcal C_\ell(u)\ne\mathcal C_\ell(v)\}}\dist_G(z,\mathrm{Center}_\ell(z))
 \right]&= O(w(e)\,r_\ell(z)).
\end{align*}
\end{lemma}

\begin{proof}
Fix an edge $e=(u,v)$ and either endpoint $z$, and write $D=D_\ell$ and $\mathcal C=\mathcal C_\ell$. If $w(e)>\frac{D}{2}$, then the first claim follows trivially, and the second follows from $\mathbb E[\dist_G(z,\mathrm{Center}_\ell(z))]=O(r_\ell(z)D)=O(r_\ell(z)w(e))$ by \Cref{lem:dist-to-center}. Thus, assume that $w(e)\leq\frac{D}{2}$ and fix the permutation $\pi$. Then $\dist_G(u,v)\leq\frac{D}{2}$, so \Cref{clm:touch-cover} applies to $Z=\{u,v\}$. We write $\mathcal E_{\mathrm{touch}}(i,e)\coloneqq\mathcal E_{\mathrm{touch}}(\pi(i),e)$ and $\mathcal E_{\mathrm{cover}}(i,e)\coloneqq\mathcal E_{\mathrm{cover}}(\pi(i),e)$.

We define one more event, $\mathcal E_{\mathrm{cut}}(i,e)\coloneqq
\{U_j\cap\{u,v\}=\emptyset\ \forall j<i
\quad\text{and}\quad |U_i\cap\{u,v\}|=1\}$. It follows from the first guarantee of \Cref{thm:blur} that for any fixed value of $\vec R$, we have
\begin{equation}\label{eq:cut-R}
    \mathbb P[\mathcal E_{\mathrm{cut}}(i,e)\mid\pi,\vec R]
    =O\left(\frac{w(e)}D\right).
\end{equation}
An edge is cut precisely when the first set $U_i$ containing either endpoint contains exactly one endpoint. Thus, $\{e\in\delta(\mathcal C)\}=\bigcup_i\mathcal E_{\mathrm{cut}}(i,e)$.

Let $S\coloneqq\{i\in[n]:\mathcal E_{\mathrm{touch}}(i,e)\}$ and, for each $i\in[n]$, let $A_i\coloneqq\bigcap_{j\leq i}\mathcal E_{\mathrm{cover}}(j,e)^c$. By \Cref{clm:touch-cover}(i) and~(ii), if $e$ is cut at index $i$, then $i$ touches $e$, and no $j\le i$ covers $e$, since a covering index puts both endpoints into its blurred set. That is,
\begin{equation}\label{eq:cut-requires}
    \mathcal E_{\mathrm{cut}}(i,e)\implies i\in S\text{ and }A_i\text{ occurs}.
\end{equation}
Define $J\coloneqq\sum_{i\in S}\ind_{A_i}$, the number of indices touching $e$ before the first index covering $e$. When inspecting the indices in their original order, conditional on an index touching $e$, its probability of covering $e$ is at least $e^{-2}$ by \Cref{clm:touch-cover}(iii). Consequently, $\mathbb P[J= k\mid\pi] \leq \mathbb P[J\geq k\mid\pi] \le (1-e^{-2})^k$. Averaging over $\pi$ and summing this geometric tail gives
\begin{equation}\label{eq:touch-count}
    \mathbb E[J^2] = \sum_{k \geq 1} k^2 \cdot \Pr[J = k] = O(1).
\end{equation}

Combining the above observations, we obtain
\begin{align*}
\mathbb P[e\in\delta(\mathcal C)]
&\leq
\mathbb E_{\pi,\vec{R}}\left[
\sum_{i\in S}\ind_{A_i}\,
\mathbb P[\mathcal E_{\mathrm{cut}}(i,e)\mid\pi,\vec R]
\right]
&&\text{by~\eqref{eq:cut-requires}}\\
&\leq
O\left(\frac{w(e)}D\right)\mathbb E[J]
&&\text{by~\eqref{eq:cut-R}}\\
&=
O\left(\frac{w(e)}D\right)
&&\text{by~\eqref{eq:touch-count}}.
\end{align*}
For the second claim, recall from \Cref{lem:dist-to-center} that $\dist_G(z,\mathrm{Center}_\ell(z)) \le F_\ell(z)$ and $F_\ell(z)$ is determined by $\pi$ and $\vec R$. Hence
\begin{align*}
\mathbb E[\ind_{\{e\in\delta(\mathcal C)\}}F_\ell(z)]
&\leq
\mathbb E_{\pi,\vec{R}}\left[
F_\ell(z)\sum_{i\in S}\ind_{A_i}\,
\mathbb P[\mathcal E_{\mathrm{cut}}(i,e)\mid\pi,\vec R]
\right]
&&\text{by~\eqref{eq:cut-requires}}\\
&\leq
O\left(\frac{w(e)}D\right)\mathbb E[F_\ell(z)J]
&&\text{by~\eqref{eq:cut-R}}\\
&\leq
O\left(\frac{w(e)}D\right)
\sqrt{\mathbb E[F_\ell(z)^2]\,\mathbb E[J^2]}
&&\text{by Cauchy--Schwarz}\\
&=
O\left(\frac{w(e)}D\right)\sqrt{\mathbb E[F_\ell(z)^2]}
&&\text{by~\eqref{eq:touch-count}}\\
&=
O\left(w(e)\,r_\ell(z)\right)
&&\text{by~\Cref{lem:dist-to-center}}.\qedhere
\end{align*}
\end{proof}
\begin{corollary}\label{cor:ldd}
\Cref{alg:blurry-exp-ckr} outputs an LDD with slack $O(\log n)$.
\end{corollary}
\begin{proof}
Every cluster with center $w$ is contained in $U_w\subseteq B_G(w,R_w+D/10)$ by \eqref{eq:outer-containment}, and $\max_w R_w=O(D\log n)$ with high probability. Hence, every cluster has weak diameter $O(D\log n)$ with high probability. By \Cref{lem:weighted}, every edge $e$ is cut with probability $O(w(e)/D)$. Rescaling $D$ by a $\Theta(\log n)$ factor gives diameter parameter $D$.
\end{proof}

\subsection{Tree Embedding}
\label{sec:tree-embedding}

\paragraph{Construction.}
Recall that $\mathcal C_0 = \{\{v\}\}_v$, $\mathcal C_L = \{V\}$, and $\mathcal C_\ell$ for $0 < \ell < L$ is computed by \Cref{alg:blurry-exp-ckr} with parameter $D_\ell = 2^\ell$, independently for each level. For $0 \leq \ell \leq L$, let $\mathcal C_{\geq \ell}$ be the coarsest common refinement of $\mathcal C_\ell, \mathcal C_{\ell+1}, \dots, \mathcal C_L$. Since these partitions form a laminar family, they induce a tree $T$: it has a node for each cluster $C \in \mathcal C_{\geq \ell}$ and, for $\ell < L$, an edge to the node of the cluster $C' \in \mathcal C_{\geq \ell+1}$ with $C \subseteq C'$, of weight
\[
  \dist_G\bigl(\mathrm{Center}_\ell(x), \mathrm{Center}_{\ell+1}(x)\bigr) \qquad \text{for any } x \in C.
\]
This is well defined since all vertices in a cluster of $\mathcal C_\ell$ have the same center. The leaves of $T$ are the singletons $\{v\}$, which we identify with $v$.

\begin{theorem}[Tight tree embedding]
\label{thm:tree-embedding}
The tree $T$ is an $O(\log n)$-approximate probabilistic tree embedding of $G$.
\end{theorem}

\begin{proof}
Fix $u, v \in V$, and let $\ell^\star$ be the smallest level with $\mathcal C_{\geq \ell^\star}(u) = \mathcal C_{\geq \ell^\star}(v)$. Since the partitions are refining, the tree path from $u$ to $v$ climbs to the node of this cluster and descends again, so
\[
  \dist_T(u, v) = \sum_{0 \leq \ell < \ell^\star} \sum_{z \in \{u, v\}} \dist_G\bigl(\mathrm{Center}_\ell(z), \mathrm{Center}_{\ell+1}(z)\bigr).
\]
Since $\mathrm{Center}_0(z) = z$ and $\mathrm{Center}_{\ell^\star}(u) = \mathrm{Center}_{\ell^\star}(v)$, the triangle inequality gives $\dist_T(u, v) \geq \dist_G(u, v)$.

For the upper bound, it suffices by the triangle inequality in $T$ to consider an edge $e = (u, v)$. We bound each summand by $\dist_G(z, \mathrm{Center}_\ell(z)) + \dist_G(z, \mathrm{Center}_{\ell+1}(z))$ and use that $\ell < \ell^\star$ only if $u$ and $v$ are separated in some $\mathcal C_{\ell'}$ with $\ell' \geq \ell$. Since $\mathrm{Center}_0(z) = z$, each term $\dist_G(z, \mathrm{Center}_k(z))$ then appears at most twice, which gives
\[
  \dist_T(u, v) \leq 2 \sum_{z \in \{u, v\}} \sum_{0 < k \leq L} \sum_{\ell' \geq k - 1} \ind_{\{\mathcal C_{\ell'}(u) \neq \mathcal C_{\ell'}(v)\}}\, \dist_G\bigl(z, \mathrm{Center}_k(z)\bigr).
\]
The bounds of \Cref{lem:dist-to-center,lem:weighted} hold at every level; at levels $0$ and $L$ and at levels with $D_\ell < 20$, they hold trivially since $w(e) \geq 1$ and all distances in $G$ are below $2^L$. For $\ell' = k$, the expectation of a term is $O(w(e)\, r_k(z))$ by the second claim of \Cref{lem:weighted}. For $\ell' \neq k$, the two factors depend on different levels and are therefore independent, so by \Cref{lem:dist-to-center} and the first claim of \Cref{lem:weighted}, the expectation is $O(r_k(z)\, 2^k) \cdot O(w(e)\, 2^{-\ell'})$. Summing these bounds and using \Cref{clm:profile}(i), we obtain
\begin{align*}
  \mathbb E[\dist_T(u, v)]
  &\leq 2 \sum_{z \in \{u, v\}} \sum_{0 < k \leq L} \Bigl( O\bigl(w(e)\, r_k(z)\bigr) + \sum_{\ell' \geq k - 1} O\bigl(r_k(z)\, 2^k\bigr) \cdot O\bigl(w(e)\, 2^{-\ell'}\bigr) \Bigr) \\
  &= O(w(e)) \sum_{z \in \{u, v\}} \sum_{0 < k \leq L} r_k(z) \Bigl( 1 + \sum_{\ell' \geq k - 1} 2^{k - \ell'} \Bigr) \\
  &= O(w(e)) \sum_{z \in \{u, v\}} \sum_{0 < k \leq L} r_k(z) \\
  &= O(\log n) \cdot w(e). \qedhere
\end{align*}
\end{proof}

\begin{remark}
All results of this section also hold for \Cref{alg:exp-ckr}, where $X_w = U_w = B_G(w, R_w)$: \Cref{clm:touch-cover} and \Cref{lem:dist-to-center} hold verbatim, and in the proof of \Cref{lem:weighted}, \eqref{eq:cut-R} is replaced by memorylessness. Conditioned on the center $\pi(i)$ touching but not covering $e$, the radius
$R_i$ cuts $e$ with probability $O(w(e)/D)$. If we replace
$\mathcal{E}_{\mathrm{touch}}(w,z)$ by $\mathcal{E}_{\mathrm{touch}}(w,e)$ in
the definition of $F_\ell(z)$, which can only increase $F_\ell(z)$ and costs a
factor $e^{1/2}$ in Lemma~4.5 since $w(e) \le D/2$, then $F_\ell(z)$ no longer
depends on the exact value of $R_i$.
\end{remark}

\section{Recourse and Improving Sets}\label{sec:recourse}

In \Cref{subsec:overviewBlurryBall}, we sketched why it suffices for center $i$ to explore the vertices that satisfy the relaxed condition \eqref{eq:relaxed-condition}, and why the total size of these sets is small. In this section, we make this precise, with one further relaxation: it is good enough to compare against the centers of previous dyadic epochs. We group the indices into epochs $\{1\},\{2\},\{3,4\},\{5,\dots,8\},\dots$ of doubling length, and compare the shifted distance of center $i$ only against the best shifted distance over all centers of previous epochs. This can only enlarge the sets of explored vertices, but the previous epochs still contain at least $i/2$ centers, and as we will see, the total size of the improving sets is still small.

In \Cref{sec:improving-sets}, we formally define improving sets and bound their total size, and in \Cref{sec:anchors}, we show how to maintain approximations to the minimum shifted distance over all centers of previous epochs.

\subsection{Improving Sets}\label{sec:improving-sets}
Given a graph $G^{(t)}$, a permutation $\pi$ of the vertices and radii $\vec{R}$, define for each vertex $v \in V$ and index $i\in[n]$ the variable $\rho^{(t)}_i(v) \coloneqq \dist_{G^{(t)}}(\pi(i),v)-R_i$, where the superscript $t$ indicates the current graph. For each $0\le s\le n$, let $\mu^{(t)}_s(v)\coloneqq\min\{0,\min_{j\le s}\rho^{(t)}_j(v)\}$ be the best shifted distance among the first $s$ centers. We call $\mu^{(t)}_s(v)$ the \emph{anchor} of $v$ for the first $s$ centers, since the shifted distances of later centers are compared against it. In particular, $\mu^{(t)}_0(v)=0$.

\begin{definition}[Epoch Improving Sets]\label{def:epochImproving}
For each index $i>1$, let $s(i)$ be the power of two with $s(i) < i \le 2s(i)$, and let $s(1) \coloneqq 0$. Define
\begin{equation*}
    \mathcal{A}^{(t)}_i \coloneqq \{v \in V: \rho^{(t)}_i(v) \le \mu^{(t)}_{s(i)}(v)+D\}.
\end{equation*}
\end{definition}

We call $\mu^{(t)}_{s(i)}(v)$ the \emph{epoch anchor} of $v$ for center $i$: $\pi(1),\dots,\pi(s(i))$ are exactly the centers of the epochs preceding the epoch of $i$..

The following lemma is the main result of this subsection.
\begin{lemma}\label{lem:totalImprovingVolume}
For a uniformly random permutation $\pi$ and independently drawn radii
$R_i\sim\mathrm{Exp}(1/D)$, let $\{G^{(t)}\}_{t=0}^T$ be an input sequence of
graphs undergoing edge insertions specified by an oblivious adversary. Then,
\[
\E\left[\sum_i \vol\left(\bigcup_t \mathcal{A}^{(t)}_i\right)\right]
=
O(m \log^2 n),
\]
where volumes are measured in the final graph, which has $m$ edges.
\end{lemma}
We will show that for a fixed vertex $v \in V$ and index $i \in [n]$, we have
\begin{equation}\label{eq:almost-improving-recourse}
    \mathbb{P}\left[v \in \bigcup_t\mathcal{A}^{(t)}_i\right] \le \frac{2e\cdot (1+H_n)}{i}.
\end{equation}
\Cref{lem:totalImprovingVolume} then follows by linearity of expectation.

In the following argument, we index the radii by vertices rather than by positions in the permutation. Since the radii are independent and identically distributed and independent of $\pi$, we may equivalently sample a radius $R_u$ for each vertex $u$ independently of $\pi$, and use $R_{\pi(i)}$ as the radius of the center at position $i$.

The idea of the following claim is to fix a set $S$ of candidate centers, and to count how many candidates are ever close to having the best shifted distance to $v$ throughout the sequence of updates. For MPX, we proved something very similar in \Cref{lem:mpx-recourse}: the minimizer changes at most $H_{|S|}$ times in expectation, so the expected number of different candidates that ever have the best shifted distance is at most $1+H_{|S|}$. Now, we also count candidates that are up to $D$ away from winning. However, whether a candidate $u$ is ever within $D$ of winning is determined by a single threshold on its radius $R_u$, and this threshold depends only on the radii of the other candidates. Compared to the threshold for ever winning, it is lower by exactly $D$, so since $R_u \sim \mathrm{Exp}(1/D)$, the probability of surpassing it increases by at most a factor of $e$. This allows us to simply compare with MPX and apply \Cref{lem:mpx-recourse} as a black box.

\begin{claim}\label{clm:improving-size}
    Fix a nonempty subset of vertices $S \subseteq V$. Then, for each $x \in S$, let $\alpha^{(t)}_x\coloneqq \dist_{G^{(t)}}(x,v)$ and $\rho^{(t)}_x = \alpha^{(t)}_x-R_x$. Additionally, for each $u \in S$, let $\mu^{(t)}_{-u}(S) \coloneqq \min\{0,\min_{x \in S\setminus\{u\}} \rho^{(t)}_x\}$. Finally, define
    \begin{equation*}
        \mathcal{W}_v^{(t)}(S) \coloneqq \{u \in S : \rho_u^{(t)} \le \mu_{-u}^{(t)}(S)+D\}.
    \end{equation*}
    Then,
    \begin{equation*}
       \mathbb{E}\left[\left|\bigcup_t\mathcal{W}_v^{(t)}(S)\right|\right] \le e \cdot (1+H_{|S|}).
    \end{equation*}
\end{claim}
\begin{proof}
    Define $I^{(t)}(S) \coloneqq \{u \in S : \rho_u^{(t)} \le \mu_{-u}^{(t)}(S)\}$. For each vertex $u \in S$, define the overall threshold $\tau_u \coloneqq \min_t\{\alpha_u^{(t)}-\mu_{-u}^{(t)}(S)\}$. It is clear that
    \begin{equation*}
        u \in \bigcup_t I^{(t)}(S) \iff R_u \ge \tau_u \qquad \text{and} \qquad u \in \bigcup_t \mathcal{W}_v^{(t)}(S) \iff R_u \ge \tau_u-D.
    \end{equation*}
    Since the graph sequence is specified by an oblivious adversary, $\tau_u$ depends only on the radii of vertices other than $u$. Conditioning on these radii and then averaging gives
    \[
        \mathbb{P}[R_u \ge \tau_u-D]
        \le e\cdot \mathbb{P}[R_u \ge \tau_u].
    \]
    Introduce a dummy competitor $0\notin S$ with $\rho_0^{(t)}=0$ for every $t$. We conclude that
    \begin{align*}
        \sum_{u\in S} \mathbb{P}\left[u \in \bigcup_t\mathcal{W}_v^{(t)}(S)\right]
        &=
        \sum_{u\in S} \mathbb{P}[R_u \ge \tau_u-D]\\
        &\le
        \sum_{u\in S} e\cdot \mathbb{P}[R_u \ge \tau_u]\\
        &=e \cdot \mathbb{E}\left[\sum_{u\in S}\mathds{1}\left\{u \in \bigcup_t I^{(t)}(S)\right\}\right]\\
        &\le e \cdot \mathbb{E}\left[\sum_{u\in S}\mathds{1}\left\{u \in \bigcup_t \arg\min_{x\in S\cup\{0\}} \rho_x^{(t)}\right\}\right]\\
        &\le e \cdot \left(1 + \mathbb{E}\left[\sum_{t=0}^{T-1}\mathds{1}\left\{\arg\min_{x\in S\cup\{0\}} \rho_x^{(t+1)} \neq \arg\min_{x\in S\cup\{0\}} \rho_x^{(t)}\right\}\right]\right)\\
        &\le e \cdot(1+H_{|S|}),
    \end{align*}
    where the final inequality follows from \Cref{lem:mpx-recourse}, applied to the variables $\rho_x^{(t)}$, ${x\in S \cup \{0\}}$, in reverse time. Reversing time makes the distances $\alpha_x^{(t)}$ nondecreasing and preserves the number of changes to the minimizer. Splitting simultaneous increases into single-coordinate increases can only increase this number.
\end{proof}

To prove \eqref{eq:almost-improving-recourse}, we use the random permutation $\pi$. Write $s \coloneqq s(i)$ and note that $s < i$. We condition on the unordered set $S = \{\pi(1),\pi(2),\dots,\pi(s)\} \cup \{\pi(i)\}$ of size $s+1$ and the vertex-indexed radii $\vec R$. Since $S \setminus \{\pi(i)\} = \{\pi(1),\dots,\pi(s)\}$, we have $\mu^{(t)}_{-\pi(i)}(S) = \mu^{(t)}_{s}(v)$, and hence $v \in \mathcal{A}^{(t)}_i$ if and only if $\pi(i) \in \mathcal{W}^{(t)}_v(S)$. By the law of total probability,
\begin{align*}
     \mathbb{P}\left[v \in \bigcup_t\mathcal{A}^{(t)}_i\right]
     &= \mathbb{E}_{S,\vec{R}}\left[ \mathbb{P}_{\pi}\left[\pi(i) \in \bigcup_t\mathcal{W}_v^{(t)}(S)\,\mid\,S,\vec R\right]\right]\\
     &= \frac{1}{s+1}\mathbb{E}_{S,\vec{R}}\left[ \left|\bigcup_t\mathcal{W}_v^{(t)}(S)\right|\right]\\
     &\le\frac{e\cdot (1+H_n)}{s+1}\\
     &\le\frac{2e\cdot (1+H_n)}{i},
\end{align*}
where the second equality uses the fact that $\pi$ arranges $S$ on the positions $1,\dots,s,i$ in uniformly random order, so the distribution of $\pi(i)$ conditional on $S$ and $\vec R$ is uniform over $S$. The first inequality follows from \Cref{clm:improving-size}, and the last inequality uses $i \le 2(s+1)$.

Since~\eqref{eq:almost-improving-recourse} depends only on the set of graphs
$\{G^{(t)}\}_t$ and not on their order, it also
holds for edge deletions.

\subsection{Maintaining Approximations to \texorpdfstring{$\mu$}{}.}\label{sec:anchors}

The epoch improving sets only compare against the anchors $\mu_s$ for powers of two $s$. The following lemma, which we apply with $c_j = \pi(j)$, shows that these $O(\log n)$ anchors can be maintained approximately.

\begin{lemma}[Partially dynamic dyadic anchors]
\label{lem:partially-dynamic-anchors}
Let $G_t$ be an undirected graph on $n$ vertices with positive
integer edge lengths in $[1,n^{O(1)}]$, undergoing either only
edge insertions or only edge deletions. Let $m$ be the number of all edges
present initially or inserted later.

Fix an ordering $c_1,\ldots,c_n$, a scale $1\le D\le n^{O(1)}$,
and shifts $R_j\in[0,100D\log n]$. Set
\[
 \Gamma=2^{\lceil(\log_2 n)^{2/3}\rceil},
 \qquad \delta_D=\frac{D}{100\Gamma}.
\]
For every power of two $s<n$, define
\[
 \mu_s^{(t)}(v)=
 \min\left\{0,\min_{j\le s}
       \bigl(d_{G_t}(c_j,v)-R_j\bigr)\right\}.
\]
There is a deterministic algorithm maintaining estimates
$\widehat\mu_s^{(t)}(v)$ simultaneously for all such $s$ and
all $v\in V$, satisfying
\[
 \mu_s^{(t)}(v)\le\widehat\mu_s^{(t)}(v)
 \le\mu_s^{(t)}(v)+\delta_D.
\]
The estimates are nonincreasing under insertions and
nondecreasing under deletions. Initialization, all updates,
and reporting every changed estimate take total time
$(m+n)^{1+o(1)}$.
\end{lemma}

\begin{proof}
Set $B=D\lceil200\log n\rceil$. For each power of two $s<n$,
add a source $q$ with edges of length $B$ to every vertex
and additional edges of length $B-R_j$ to $c_j$ for $j\le s$.
Its exact source distances are
\[
 d(q,v)=B+\mu_s^{(t)}(v).
\]
All auxiliary edges are fixed, so the augmented graph has
the same update direction as $G_t$.

Round every edge length upward to a multiple of
\[
 h=\frac{\delta_D}{4(n+1)}
\]
and scale by $1/h$. Rounding increases each source distance
by at most $nh<\delta_D/4$. The direct edges of length $B$
are unchanged, so rounded source distances remain at most $B$.

Since $B > R_j$ for all $j$, the scaled lengths are positive integers.
They are also polynomially bounded. We maintain the distances from $q$
using \Cref{thm:partially-dynamic-sssp}. Its relative accuracy satisfies
$\varepsilon_{\mathrm{SSSP}}\le\xi\coloneqq\delta_D/(4B)$ for sufficiently
large $n$, since $\xi=2^{-O((\log n)^{2/3})}$. The augmented graph has
$O(m)$ edges, so this takes $m^{1+o(1)}$ total time
per prefix. Summing over
$O(\log n)$ prefixes preserves $m^{1+o(1)}$ total time.

Rescale the resulting estimate $b_t(v)$ and put
\[
 e_t(v)=\min\{0,b_t(v)-B\}.
\]
The rounding and relative errors give
\[
 \mu_s^{(t)}(v)\le e_t(v)
 \le\mu_s^{(t)}(v)+\delta_D/2.
\]
Define $\widehat\mu_s^{(t)}(v)=e_t(v)$. Since the estimates of
\Cref{thm:partially-dynamic-sssp} are nonincreasing under insertions
and nondecreasing under deletions, so are these.
\end{proof}

\section{Incremental LDD and Tree Embedding}

In this section, we give an algorithm to maintain the ``blurry exponential CKR'' low-diameter decomposition under a sequence of edge insertions. The input graphs
\[
G^{(1)}\subseteq G^{(2)} \subseteq \cdots\subseteq G^{(T)},
\]
all have the same vertex set $V$. All random choices (the
permutation $\pi$, the exponential radii $\vec R$, and the radii $\{\vec r_i\}_i$ used for blurry ball growing) are made once at initialization and then fixed
throughout the insertion sequence.
In this section, we never use that the order of the centers is random; this randomness only matters in the results we cite from earlier sections. We therefore write $c_i\coloneqq\pi(i)$ for the center at position $i$.

\paragraph{Overview.}
In \Cref{sec:incr-blur}, we describe a data structure that maintains the \textsc{Blur} process under edge insertions to the graph and vertex insertions into the source set. In \Cref{sec:incr-algorithm}, we maintain for each center $c_i$ a growing set $S_i$ of relevant vertices, the \emph{candidate set} of $c_i$, on which we run the SSSP data structure and the blur data structure for $c_i$. Next, in \Cref{sec:incr-correctness}, we show correctness by proving that the maintained clustering is the output of an execution of \Cref{alg:blurry-exp-ckr}, even though all computations are local to the candidate sets. Finally, in \Cref{sec:incr-recourse-runtime}, we combine these ingredients to obtain the incremental LDD of \Cref{thm:mainLDD}, and in \Cref{sec:incr-tree}, we use it to obtain the incremental tree embedding of \Cref{thm:mainTree}.

\paragraph{Assumptions and Notation.}

We use incremental $(1+\eps^2)$-approximate SSSP from \Cref{thm:partially-dynamic-sssp} for $\eps = \frac{1}{400\log{n}}$.\footnote{The required accuracy $\varepsilon^2$ depends on the original $n$,
even for small local instances. Adding dummy vertices with a single edge to the source and using the
arbitrary-weight version of \cite{liu2025incremental} provide this accuracy in
$M\cdot n^{o(1)}$ total time for local size $M$; vertex
insertions are handled by rebuilding with doubled capacity.} Throughout this section, we assume that $R_i\le 100D\log n$ for all $i\in[n]$, which holds with high probability.\footnote{In both dynamic algorithms, we declare failure at initialization if any center
radius exceeds this bound. By a union bound over all centers and scales, this
occurs with probability $n^{-\Omega(1)}$. Conditioned on not failing, the expectation of every nonnegative quantity
analyzed in Sections~4 and~5 increases by a factor of at most
$1 + n^{-\Omega(1)}$.} We use the blur parameters $\alpha=1/(2\log n)$, $\sigma=D/20$ and $K=\lfloor\log\sigma/\log(1/\alpha)\rfloor+1$ of \Cref{alg:blur}; for $D<20$, we have $\sigma<1$, so $K=0$ and blur is omitted.

We use the notation of \Cref{def:epochImproving}, dropping the superscript $t$ when referring to the current graph $G$. That is, for each index $i\in[n]$, we have $\rho_i(v) = \dist_G(c_i,v)-R_i$, $\mu_s(v)=\min\{0,\min_{j\le s}\rho_j(v)\}$, and
\[
\mathcal{A}_i
=
\left\{
v\in V:
\rho_i(v) \le \mu_{s(i)}(v)+D
\right\}.
\]

\subsection{Maintaining Blurry Ball Growing}\label{sec:incr-blur}
We first give a data structure that maintains one execution of \textsc{Blur} on a graph $G$ undergoing vertex and edge insertions, where the initial set $X_0$ only grows. Our algorithm uses one instance of it for each center. At stage $k$, the previous set
is denoted by $X_{k-1}$, and $s_k$ is a fresh root for that stage.

Instead of contracting $X_{k-1}$, we add a zero-weight edge from $s_k$ to each
vertex in $X_{k-1}$. This gives exactly the same source distances but has the advantage that when $X_{k-1}$ grows after an insertion, the change
can be represented solely by inserting additional zero-weight edges.

\vspace{0.5em}
\begin{algorithm}[H]
\caption{\textsc{IncrementalBlur}}
\label{alg:incremental-blur}
\Comment{Maintain $X_0\subseteq X_1\subseteq\cdots\subseteq X_K$ on a graph $G$ undergoing insertions}

\Procedure{\Initialize{$G,X_0,\vec r$}}{
    \For{$k=1$ \KwTo $K$}{
        Let $G^k$ be $G$ together with a root $s_k$ and
        zero-weight edges $\{(s_k,v):v\in X_{k-1}\}$\;

        Initialize an incremental $(1+\varepsilon^2)$-approximate SSSP
        structure $\mathcal D_k$ on $G^k$ with source $s_k$\;

        $X_k\gets X_{k-1}\cup
        \{v:\widetilde d(s_k,v)\leq r_k\}$\;
    }
}

\Procedure{\Insert{$z$}}{
    \For{$k=1$ \KwTo $K$}{
        Insert the vertex or edge $z$ into $\mathcal D_k$\;
    }
    Process all estimate updates using
        \ProcessEstimateUpdate\;
}

\Procedure{\InsertInitialVertex{$v$}}{
    $X_0\gets X_0\cup\{v\}$\;
    Insert the zero-weight edge $(s_1,v)$ into $\mathcal D_1$\;
    Process all estimate updates using
    \ProcessEstimateUpdate\;
}

\Procedure{\ProcessEstimateUpdate{$k,v$}}{
    \If{$v\notin X_k$ \textbf{and}
    $\widetilde d(s_k,v)\leq r_k$}{
        $X_k\gets X_k\cup\{v\}$\;

        \If{$k<K$}{
            Insert the zero-weight edge $(s_{k+1},v)$ into
            $\mathcal D_{k+1}$\;
            Process all estimate updates using
            \ProcessEstimateUpdate\;
        }
    }
}
\end{algorithm}
\vspace{0.5em}

\begin{lemma}[Incremental blur]\label{lem:incremental-blur-repeated-ball}
Let $G$ be a graph undergoing vertex and edge insertions, let $X_0\subseteq V(G)$ be an initial set that only grows, and let
$\vec r=(r_1,\ldots,r_K)$ be a vector of radii. After each update, the data structure
\Cref{alg:incremental-blur} maintains sets
$X_0\subseteq X_1\subseteq\cdots\subseteq X_K$ satisfying
\[
B_G\left(X_{k-1},\frac{r_k}{1+\varepsilon^2}\right)
\subseteq X_k\subseteq
B_G(X_{k-1},r_k)
\qquad\text{for every }k\in[K].
\]
\end{lemma}

\begin{proof}
At stage $k$, the zero-weight edges from $s_k$ to $X_{k-1}$ ensure that
\[
\dist_{G^k}(s_k,v)=\dist_G(X_{k-1},v)
\qquad\forall v\in V(G).
\]
Since $\mathcal D_k$ maintains $(1+\varepsilon^2)$-approximate distance
estimates,
\[
\dist_G(X_{k-1},v)
\leq
\widetilde d(s_k,v)
\leq
(1+\varepsilon^2)\dist_G(X_{k-1},v).
\]
The estimates are nonincreasing, and every vertex that enters $X_{k-1}$ receives a zero-weight edge from $s_k$ and hence the estimate $0$. Therefore, the update rule maintains
\[
X_k
=
X_{k-1}\cup
\{v\in V(G):\widetilde d(s_k,v)\leq r_k\}.
\]
This set contains every vertex at distance at most
$r_k/(1+\varepsilon^2)$ from $X_{k-1}$ and no vertex at distance
greater than $r_k$ from $X_{k-1}$.
\end{proof}

\subsection{The Incremental Algorithm}\label{sec:incr-algorithm}
Our algorithm maintains for each $i$ a monotonically increasing set $S_i$ of relevant vertices, the \emph{candidate set} of $c_i$, together with its one-hop buffer $\overline S_i=S_i\cup N_G(S_i)$. On the graph $G_i=(\overline S_i,E(S_i,V),w)$, we maintain an incremental
approximate SSSP structure $\mathcal D_i$ rooted at $c_i$, and on the induced subgraph $G[S_i]$, we maintain an instance $\mathcal B_i$ of \Cref{alg:incremental-blur}. Write
\[
\widetilde d_i(v)=
\begin{cases}
\text{the estimate maintained by $\mathcal D_i$ for $v$},&
v\in\overline S_i,\\
\infty,&v\notin\overline S_i,
\end{cases}
\]
and define
\[
\widetilde\rho_i(v) \coloneq \widetilde d_i(v)-R_i.
\]

To decide which vertices are relevant to center $i$, we compare $\widetilde\rho_i$ with the epoch anchors $\mu_{s(i)}$. Intuitively, if the shifted distance of a vertex $v$ to $c_i$ exceeds the smallest shifted distance over all previous epochs by almost $D$, then $v$ is either too far from $c_i$ to enter $X_{i,K}$, or it already lies in $X_{j,K}$ for some $j\le s(i)$. In both cases, $v$ cannot join $C_i$, so we do not need to include $v$ in our data structure for center $i$. Conversely, the promotion condition below is a slightly stricter version of the condition defining $\mathcal{A}_i$, so we can show that every vertex that enters $S_i$ lies in $\mathcal{A}_i$ at that time. Since the improving sets have small total volume by \Cref{lem:totalImprovingVolume}, so do the candidate sets, and this is what bounds the total work of the algorithm.

By \Cref{lem:partially-dynamic-anchors}, applied to the ordering $c_1,\dots,c_n$, we maintain estimates $\widehat\mu_s(v)$ for all powers of two $s<n$ and all $v\in V$ using $O(\log n)$ incremental SSSP data structures, such that
\[
\mu_s(v)\le\widehat\mu_s(v)\le\mu_s(v)+\delta_D,
\]
where $\delta_D=D/(100\Gamma)$. We set $\widehat\mu_0\coloneqq 0$. After each edge insertion, we first update these estimates. Whenever $\widetilde\rho_i(v)$ decreases, the pair $(i,v)$ is placed in a queue. Since $\widehat\mu_{s(i)}(v)$ is nonincreasing, its changes can only make the promotion condition harder to satisfy, so they do not generate events. Processing an event may add $v$ to $S_i$, which in turn inserts
new vertices and edges into $G_i$, $\mathcal D_i$ and $\mathcal B_i$ and generates further events.

The blur structure $\mathcal B_i$ maintains the sets $X_{i,0}\subseteq X_{i,1}\subseteq\cdots\subseteq X_{i,K}$ of \Cref{alg:incremental-blur} with radii $\vec r_i$. Its initial set $X_{i,0}$ consists of $c_i$ and the vertices $v\in S_i$ with $\widetilde\rho_i(v)\le0$, and $X_{i,K}$ is the blurred set of center $i$.

The clustering is determined by the sets $X_{i,K}$. For an ordered family $(F_i)_i$, write
\[
 \operatorname{firstcover}((F_i)_i)(v)=\min\{i:v\in F_i\}.
\]
We assign each vertex $v$ to the first index $i$ with $v\in X_{i,K}$, i.e., we maintain the clustering $\mathcal C=\{C_i\}_i$ as the first-cover partition of $(X_{i,K})_i$:
\begin{equation}\label{eq:incremental-output}
C_i=X_{i,K}\setminus\bigcup_{j<i}X_{j,K}.
\end{equation}
Every vertex is covered since $c_i\in X_{i,0}\subseteq X_{i,K}$.

\vspace{0.5em}
\begin{algorithm}[H]
\caption{\textsc{IncrementalBlurryCKR}}
\label{alg:incremental-ball-carving}
\Comment{Maintain the clustering $\mathcal C$}

\Procedure{\Initialize{$G,D$}}{
    Draw a uniformly random permutation $\pi:[n]\to V$, and let $c_i\coloneqq\pi(i)$\;

    \For{$i=1$ \KwTo $n$}{
        Draw $R_i\sim\operatorname{Exp}(1/D)$ and
        $\vec r_i\sim\bigotimes_{k=1}^K
        \operatorname{Unif}[0,\alpha^{k-1}\sigma]$\;
    }

    Initialize the estimates $\widehat\mu_s$ of \Cref{lem:partially-dynamic-anchors}\;

    \For{$i=1$ \KwTo $n$}{
        $S_i\gets\{c_i\}$;
        $X_{i,0}\gets\{c_i\}$\;
        $\overline S_i\gets S_i\cup N_G(S_i)$;
        $E_i\gets E(S_i,V)$;
        $G_i \coloneqq (\overline S_i,E_i,w)$\;

        Initialize a $(1+\varepsilon^2)$-approximate SSSP structure
        $\mathcal D_i$ on $G_i$ with source $c_i$\;
        Initialize a blur structure $\mathcal B_i$ on $G[S_i]$ with initial set $X_{i,0}$ and radii $\vec r_i$\;
        Let $X_{i,1},\dots,X_{i,K}$ be the sets maintained by $\mathcal B_i$\;
    }

    Process all initial estimate updates of $\mathcal D_1,\dots,\mathcal D_n$ using
    \ProcessEstimateUpdate\;
    Maintain $\mathcal C$ as the first-cover partition of $(X_{i,K})_i$ throughout, as in \eqref{eq:incremental-output}\;
}

\Procedure{\InsertEdge{$e=(u,v)$}}{
    Insert $e$ into $G$ and update the estimates $\widehat\mu_s$\;

    \ForEach{$i\in[n]$ \textbf{with} $u\in S_i$ \textbf{or} $v\in S_i$}{
        Insert $u,v$ and $e$ into $G_i$ and $\mathcal D_i$\;
        \lIf{$u,v\in S_i$}{insert $e$ into $\mathcal B_i$}
    }

    Process all estimate updates of $\mathcal D_1,\dots,\mathcal D_n$ using
    \ProcessEstimateUpdate\;
}

\Procedure{\ProcessEstimateUpdate{$i,v$}}{
    \If{$v\in\overline S_i\setminus S_i$ \textbf{and}
    $\widetilde\rho_i(v)
    \leq\widehat\mu_{s(i)}(v)+(1-\varepsilon)D$}{
        $S_i\gets S_i\cup\{v\}$\;
        Insert $N_G(v)$ and $E(\{v\},V)$ into $G_i$ and $\mathcal D_i$\;
        Insert $v$ and $E(\{v\},S_i)$ into $\mathcal B_i$\;
    }

    \If{$v\in S_i\setminus X_{i,0}$ \textbf{and}
    $\widetilde\rho_i(v)\leq0$}{
        Insert $v$ into the initial set $X_{i,0}$ of $\mathcal B_i$\;
    }
}
\end{algorithm}
\vspace{0.5em}

Inserting a vertex or edge $z$ into $\mathcal B_i$ calls \Insert{$z$}, and inserting $v$ into its initial set calls \InsertInitialVertex{$v$}. When we say vertices or edges are added to some $G_i$, we assume that they are also added to the corresponding sets $\overline S_i$ and $E_i$. Any insertions of vertices or edges that have already been inserted into a data structure are ignored. For every vertex $u$, we store the indices $i$ with $u\in S_i$, so the loop in \InsertEdge{} enumerates exactly the graphs $G_i$ that receive $e$, in time proportional to their number.

Since $\mathcal B_i$ receives every vertex of $S_i$, every edge of $G[S_i]$ and every vertex of $X_{i,0}$, \Cref{lem:incremental-blur-repeated-ball} applies to each $\mathcal B_i$ with $G[S_i]$ in place of $G$. In particular, $X_{i,K}\subseteq S_i$.

The sets $S_i$ may contain vertices that are no longer
in $\mathcal{A}_i$ after later insertions. This is intentional: removing such vertices would require deletions
from the SSSP data structures.

By the update rules, $\overline S_i=S_i\cup N_G(S_i)$ and $\mathcal D_i$ is maintained on $G_i=(\overline S_i,E(S_i,V),w)$ with source $c_i$ at all times, since whenever a vertex joins $S_i$, all of its neighbors and incident edges are inserted into $G_i$. Moreover, the estimates never underestimate distances: since distances in $G_i$ are at least as large as in $G$ and $\widetilde d_i(v)=\infty$ for $v\notin\overline S_i$, we have $\widetilde d_i(v)\ge\dist_G(c_i,v)$ for every $v\in V$.

\begin{lemma}[candidate set invariants]\label{lem:incremental-shell-invariant}
After each edge insertion has been processed,
the following statements hold for every $i\in[n]$:
\begin{enumerate}[label=(\roman*),leftmargin=*]
    \item If $\rho_i(v) \leq \mu_{s(i)}(v)+(1-2\varepsilon)D$, then every $c_i$--$v$ shortest path lies in $G[S_i]$. In particular, $v\in S_i$.

    \item Whenever a vertex $v$ is added to $S_i$, we have $v \in \mathcal{A}_i$ at that time.
\end{enumerate}
\end{lemma}

\begin{proof}
For (i), fix a vertex $v$ satisfying $\rho_i(v)\leq \mu_{s(i)}(v)+(1-2\varepsilon)D$. Since $\mu_{s(i)}(v)\leq 0$ and $R_i\le 100D\log n$, we have
\[
\dist_G(c_i,v)
=
\rho_i(v)+R_i
\leq
(1-2\varepsilon)D+100D\log n
\leq
200D\log n.
\]
Thus,
\[
\widetilde d_i(v)-\dist_G(c_i,v)
\leq
\varepsilon^2\cdot 200D\log n
=
\frac{\varepsilon D}{2}
\]
whenever a $c_i$--$v$ shortest path lies in $G_i$.

Let $c_i=v_0,v_1,\ldots,v_\ell=v$ be any $c_i$--$v$ shortest path. For every $a\in\{0,\ldots,\ell\}$, let
$\delta_a=\dist_G(v_a,v)$. Then by the triangle inequality,
$\rho_i(v_a)=\rho_i(v)-\delta_a$ and
$\mu_{s(i)}(v_a)\geq \mu_{s(i)}(v)-\delta_a$. Consequently,
$\rho_i(v_a)
\leq
\mu_{s(i)}(v_a)+(1-2\varepsilon)D$.

We prove by induction on $a$ that $v_a\in S_i$. This is immediate for
$v_0=c_i$. Suppose that $v_0,\ldots,v_{a-1}\in S_i$. Then
$v_a\in\overline S_i$, and the shortest path from $c_i$ to $v_a$
lies in $G_i$. Since $v_a$ is no farther from $c_i$
than $v$, its additive approximation error is at most $\varepsilon D/2$.
Therefore,
\[
\begin{aligned}
\widetilde\rho_i(v_a)
&\leq
\rho_i(v_a)+\frac{\varepsilon D}{2}\\
&\leq
\mu_{s(i)}(v_a)+\left(1-\frac{3\varepsilon}{2}\right)D\\
&\leq
\widehat\mu_{s(i)}(v_a)+(1-\varepsilon)D,
\end{aligned}
\]
where the last inequality follows from \Cref{lem:partially-dynamic-anchors}.
Hence $v_a$ satisfies the promotion condition. Since $\widehat\mu_{s(i)}(v_a)$ is nonincreasing, the condition also held when $\widetilde\rho_i(v_a)$ last decreased, so $v_a$ was added to $S_i$ when that event was processed.
Thus, every vertex of the path lies in $S_i$, and so does the path itself.

For (ii), consider the instant at which $v$ was added to
$S_i$. By the promotion condition,
$\widetilde\rho_i(v)
\leq
\widehat\mu_{s(i)}(v)+(1-\varepsilon)D$.
Using non-underestimation and \Cref{lem:partially-dynamic-anchors},
\[
\rho_i(v)
\leq
\widetilde\rho_i(v)
\leq
\widehat\mu_{s(i)}(v)+(1-\varepsilon)D
\leq
\mu_{s(i)}(v)+\delta_D+(1-\varepsilon)D
\leq
\mu_{s(i)}(v)+D,
\]
where the last inequality uses $\delta_D\le\varepsilon D$, which holds for sufficiently large $n$.
Therefore $v\in \mathcal{A}_i$ when it is added to $S_i$.
\end{proof}

\subsection{Correctness}\label{sec:incr-correctness}

The sets $X_{i,k}$ are computed in the graphs $G[S_i]$ rather than in $G$, so they need not satisfy the containments of \Cref{alg:blurry-exp-ckr} with respect to balls in $G$. We therefore compare them with auxiliary sets $Y_{i,k}$, obtained by adding to $X_{i,k}$ a ball with source set $Y_{i,k-1}$ in the entire graph $G$. We will show that by construction the sets $Y_{i,k}$ are computed by a valid execution of \Cref{alg:blurry-exp-ckr} on $G$. The main work is then to show that the families $(X_{i,K})_i$ and $(Y_{i,K})_i$ result in the same first-cover partition.

For every $i\in[n]$, consider the process that sets
\[
Y_{i,0}
=
X_{i,0}\cup
B_G\left(c_i,\frac{R_i}{1+\varepsilon^2}\right)
\]
and, for every $k\in[K]$, sets
\[
Y_{i,k}
=
X_{i,k}\cup
B_G\left(
Y_{i,k-1},
\frac{r_{i,k}}{1+\varepsilon^2}
\right).
\]

We verify that the sets $Y_{i,k}$ are a possible output of the execution of \Cref{alg:blurry-exp-ckr} on the current graph that uses the same permutation $\pi$, the same radii $\vec R$, and the same blur radii $\{\vec r_i\}_i$. By non-underestimation, every $v\in X_{i,0}$ satisfies $\dist_G(c_i,v)\le\widetilde d_i(v)\le R_i$. Moreover, $R_i/(1+\varepsilon^2)\ge R_i-\varepsilon^2R_i\ge R_i-D/100$, since $R_i\le 100D\log n$. Hence,
\begin{equation}\label{eq:incremental-initial-containment}
B_G\bigl(c_i,\max\{0,R_i-D/100\}\bigr)\subseteq Y_{i,0}\subseteq B_G(c_i,R_i),
\end{equation}
as required for the initial set in \Cref{alg:blurry-exp-ckr}. Now fix $k\in[K]$. Since distances in $G[S_i]$ are at least as large as in $G$, \Cref{lem:incremental-blur-repeated-ball} gives $X_{i,k}\subseteq B_G(X_{i,k-1},r_{i,k})\subseteq B_G(Y_{i,k-1},r_{i,k})$. Together with $\varepsilon\le\alpha$, we obtain
\begin{equation}\label{eq:incremental-blur-containment}
B_G\left(Y_{i,k-1},\frac{r_{i,k}}{1+\alpha^2}\right)\subseteq Y_{i,k}\subseteq B_G(Y_{i,k-1},r_{i,k}),
\end{equation}
as required for the $k$-th set in \Cref{alg:blur}. Finally, $Y_{i,0}$ is determined by $\pi$, $\vec R$ and the update sequence, and each $Y_{i,k}$ depends on the blur radii only through $r_{i,1},\dots,r_{i,k}$. Thus, the sets $Y_{i,k}$ are indeed computed by such an execution, and its output is the first-cover partition of $(Y_{i,K})_i$. The following lemma shows that this partition coincides with \eqref{eq:incremental-output}.

\begin{lemma}[First-cover equality]After each edge insertion has been processed,
\label{lem:incremental-firstcover}
\[
 \operatorname{firstcover}((X_{i,K})_i)
 =\operatorname{firstcover}((Y_{i,K})_i).
\]
\end{lemma}

\begin{proof}
Write $A_{i}\coloneqq\bigcup_{j\le i}X_{j,K}$. We first show that
\begin{equation}\label{eq:correspondence}
    Y_{i,K}\setminus X_{i,K}\subseteq A_{i-1}
\end{equation}
for every $i\in[n]$. Fix $i\in[n]$, and suppress $i$ from the blur indices, writing $X_k=X_{i,k}$, $Y_k=Y_{i,k}$ and $r_k=r_{i,k}$. Fix $w\in Y_K\setminus A_{i-1}$. We show that $w\in X_K$.

First, we claim that $\mu_{s(i)}(w)\ge-D/2$. Otherwise, choose $j\le s(i)$ with $\rho_j(w)=\mu_{s(i)}(w)<-D/2$. Since $s(j)\le s(i)$, we have $\rho_j(w)\le \mu_{s(j)}(w)$, so \Cref{lem:incremental-shell-invariant}(i) puts a $c_j$--$w$ shortest path inside $G[S_j]$. As $\dist_G(c_j,w)<R_j$, this gives
\[
\widetilde\rho_j(w)
\le \rho_j(w)+\varepsilon^2R_j
<-D/2+D/4<0,
\]
so the update rule puts $w$ into $X_{j,0}\subseteq X_{j,K}\subseteq A_{i-1}$, a contradiction.

For $k\in\{0,\dots,K\}$, let $\lambda_k\coloneqq\sum_{h=k+1}^K r_h$. Then $\lambda_K=0$ and $\lambda_0\le\sum_k\alpha^{k-1}\sigma\le\sigma/(1-\alpha)\le D/10$. We claim that
\begin{equation}\label{eq:ballInShell}
B_G(w,D/10)\subseteq S_i,
\quad\text{and every $c_i$--$q$ shortest path with $q\in B_G(w,D/10)$ lies in $G[S_i]$.}
\end{equation}
Indeed, by the outer containments in \eqref{eq:incremental-initial-containment} and \eqref{eq:incremental-blur-containment}, $Y_K\subseteq B_G(c_i,R_i+\lambda_0)$, so $\rho_i(w)\le\lambda_0\le D/10$. Let $q\in B_G(w,D/10)$. By the triangle inequality, $\rho_i(q)\le\rho_i(w)+D/10\le D/5$, and, using $\mu_{s(i)}(w)\ge-D/2$ from above, $\mu_{s(i)}(q)\ge\mu_{s(i)}(w)-D/10\ge-3D/5$. Hence
\[
\rho_i(q)\le\mu_{s(i)}(q)+\frac{4D}{5}\le\mu_{s(i)}(q)+(1-2\varepsilon)D,
\]
and \Cref{lem:incremental-shell-invariant}(i) gives~\eqref{eq:ballInShell}.

We now show by induction on $k$ that $Y_k\cap B_G(w,\lambda_k)\subseteq X_k$. Since $\lambda_K=0$ and $w\in Y_K$, the case $k=K$ gives $w\in X_K$, which proves~\eqref{eq:correspondence}. Suppose for contradiction that $x\in(Y_k\setminus X_k)\cap B_G(w,\lambda_k)$, and recall that $\lambda_k\le\lambda_0\le D/10$. For $k=0$, the definition of $Y_0$ gives $\dist_G(c_i,x)\le R_i/(1+\varepsilon^2)$, and a $c_i$--$x$ shortest path lies in $G[S_i]\subseteq G_i$ by~\eqref{eq:ballInShell}. Hence $\widetilde d_i(x)\le(1+\varepsilon^2)\dist_G(c_i,x)\le R_i$, so the update rule puts $x\in S_i$ into $X_0$, a contradiction. For $k\ge1$, the definition of $Y_k$ gives a path $P$ from some $y\in Y_{k-1}$ to $x$ of length at most $r_k/(1+\varepsilon^2)$. Every vertex of $P$ is within distance $\lambda_k+r_k=\lambda_{k-1}$ of $w$, so $y\in Y_{k-1}\cap B_G(w,\lambda_{k-1})\subseteq X_{k-1}$ by induction, and $P$ lies in $G[S_i]$ by~\eqref{eq:ballInShell}. Thus $\dist_{G[S_i]}(X_{k-1},x)\le r_k/(1+\varepsilon^2)$, and \Cref{lem:incremental-blur-repeated-ball} gives $x\in X_k$, a contradiction.

Since \eqref{eq:correspondence} holds for every index and $X_{j,K}\subseteq Y_{j,K}$ for all $j$, we have $\bigcup_{j<i}Y_{j,K}=A_{i-1}$. Consequently,
\[
Y_{i,K}\setminus\bigcup_{j<i}Y_{j,K}
=
Y_{i,K}\setminus A_{i-1}
=
X_{i,K}\setminus A_{i-1},
\]
completing the proof.
\end{proof}

\subsection{Recourse and Running Time}\label{sec:incr-recourse-runtime}

By \Cref{lem:incremental-firstcover}, at every time step, the clustering maintained by \Cref{alg:incremental-ball-carving} is the first-cover partition of $(Y_{i,K})_i$, and hence the output of an execution of \Cref{alg:blurry-exp-ckr} on the current graph with the same random choices. In particular, it satisfies \Cref{lem:weighted} and \Cref{lem:dist-to-center}.

We can now prove our main theorem about incremental LDDs.
\begin{proof}[Proof of \Cref{thm:mainLDD} for incremental graphs.]
We show that \Cref{alg:incremental-ball-carving} satisfies the guarantees of the theorem. By \Cref{cor:ldd}, the algorithm maintains an LDD with slack $s=O(\log{n})$.

By \Cref{lem:incremental-shell-invariant}(ii), we have that $S_i\setminus\{c_i\} \subseteq \bigcup_t \mathcal{A}^{(t)}_i$. Moreover, $C_i\subseteq X_{i,K}\subseteq S_i$. Since $S_i$ is monotonically increasing and any vertex that leaves a cluster $C_i$ can never enter it again, the total recourse of the LDD is bounded by
\[
n+\sum_i\left|\bigcup_t \mathcal{A}^{(t)}_i\right|,
\]
which in expectation is at most $O(n\log^2 n)$ by \eqref{eq:almost-improving-recourse} and linearity of expectation.

For each $i \in [n]$, \Cref{alg:incremental-ball-carving} maintains an SSSP data structure $\mathcal D_i$ on $G_i$, which has at most $\vol(S_i)$ edges, measured in the final graph. Since $S_i\subseteq\{c_i\}\cup\bigcup_t\mathcal{A}^{(t)}_i$, the total number of these edges is bounded by
\begin{equation}\label{eq:volume}
    2m+\sum_i\vol\left(\bigcup_t \mathcal{A}^{(t)}_i\right),
\end{equation}
which in expectation is at most $O(m\log^2 n)$ by \Cref{lem:totalImprovingVolume}.
For each $i \in [n]$, the instance $\mathcal B_i$ maintains $O(\log n)$ SSSP data structures on $G[S_i]$ together with a root. Every event processed by these data structures is triggered by a reported estimate change or an insertion, so processing events does not increase the running time asymptotically. The estimates of \Cref{lem:partially-dynamic-anchors} take $(m+n)^{1+o(1)}$ total time.
Since the running time of \Cref{thm:partially-dynamic-sssp} is almost linear in the number of edges, the expected total work of \Cref{alg:incremental-ball-carving} is $m^{1+o(1)}$.
\end{proof}

\subsection{Incremental Tree Embedding}\label{sec:incr-tree}

Finally, we can prove our main theorem about tight incremental tree embeddings.
\begin{proof}[Proof of \Cref{thm:mainTree} for incremental graphs.]
For each level $0<\ell<L$ we maintain an LDD $\mathcal{C}_\ell$ with diameter parameter $2^\ell$ using \Cref{alg:incremental-ball-carving}, independently for each level. With each cluster $C_i \in \mathcal{C}_\ell$ we associate the center $\Center_\ell(C_i) = c_i$. By \Cref{lem:incremental-firstcover}, at every time step, each $\mathcal{C}_\ell$ together with its centers is the output of an execution of \Cref{alg:blurry-exp-ckr} on the current graph. As in \Cref{thm:tree-embedding}, we let $\mathcal{C}_0=\{\{v\}:v\in V\}$ with $\Center_0(v)=v$, and $\mathcal{C}_L=\{V\}$ with $\Center_L(v)=c^\star$ for an arbitrary fixed vertex $c^\star$.

In order to construct a tree, we need a refining hierarchy. Let $\mathcal{C}_{\ge \ell}$ be the coarsest common refinement of $\mathcal{C}_\ell,\dots,\mathcal{C}_L$. With each cluster in $\mathcal{C}_{\ge \ell}$ we associate the same center as with the cluster that contains it in $\mathcal{C}_\ell$. That is, for each $C \in \mathcal{C}_{\ge \ell}$, if $C \subseteq C' \in \mathcal{C}_\ell$, we let $\Center_{\ge \ell}(C) = \Center_{\ell}(C')$.

We maintain the following tree $T$: For each level $\ell$ and each
cluster $C\in\mathcal{C}_{\ge\ell}$, the tree contains one node.
For each $\ell<L$ and $C\subseteq C'\in\mathcal{C}_{\ge\ell+1}$,
where $C\in\mathcal{C}_{\ge\ell}$, we connect their nodes by an edge.
This is exactly the tree of \Cref{thm:tree-embedding} for the current clusterings, except for the edge weights, since we cannot afford to maintain the exact distances between centers. For $\ell>0$, we identify the node for
$C\in\mathcal{C}_{\ge\ell}$ by
$(\ell,\Center_\ell(x),\ldots,\Center_L(x))$ for any $x\in C$.

Let $a=\Center_{\ge\ell}(C)$ and
$b=\Center_{\ge\ell+1}(C')$. For each $x\in C$, the data structures $\mathcal D_i$ of levels $\ell$ and $\ell+1$ maintain estimates satisfying
\[
    \dist_G(a,x)\le \tilde d(a,x)
    \le (1+\varepsilon)\dist_G(a,x),
\]
and analogously for $b$. Indeed, let $a=c_i$. By \Cref{lem:incremental-firstcover}, \eqref{eq:outer-containment} and \eqref{eq:inner-containment}, every $x\in C\subseteq C_i$ satisfies $\rho_i(x)\le D/10$ and $\mu_{s(i)}(x)\ge-D/100$, so by \Cref{lem:incremental-shell-invariant}(i), an $a$--$x$ shortest path lies in $G_i$. At level $0$, we use $\tilde d(x,x)=0$, and at level $L$, we use one additional incremental SSSP data structure from $c^\star$. We call $\tilde d(a,x) + \tilde d(b,x)$ the proposed weight of $x$ for this edge, and we assign the edge the running minimum of the proposed weights of
all vertices $x$ that have appeared in $C$, over all estimates observed while
$x \in C \subseteq C'$, rounded up to the next power of $2$.

We first show that $T$ does not contract distances. Fix a time
$t$, and consider a proposed weight recorded at time
$t'\le t$. Since the graph is incremental,
\[
    \tilde d^{(t')}(a,x)+\tilde d^{(t')}(b,x)
    \ge \dist_{G^{(t')}}(a,b)
    \ge \dist_{G^{(t)}}(a,b).
\]
Thus the maintained edge weight is at least
$\dist_{G^{(t)}}(a,b)$, even if its minimizing vertex has left the
cluster. Applying the triangle inequality along the tree path
between any two leaves $u,v$ gives
\[
    \dist_{T^{(t)}}(u,v)\ge \dist_{G^{(t)}}(u,v).
\]

We next compare $T$ with the tree $T^\star$ of \Cref{thm:tree-embedding} for the current clusterings, whose edge weights are $\dist_G(a,b)$. The maintained minimum is at most the current proposed weight of any vertex $z$ in the child cluster $C$, and hence the edge weight is at most
\[
2(1+\varepsilon)\bigl(
\dist_G(z,\Center_{\ge\ell}(z))
+\dist_G(z,\Center_{\ge\ell+1}(z))
\bigr).
\]
The proof of \Cref{thm:tree-embedding} upper bounds the edge weights of $T^\star$ by exactly this expression without the factor $2(1+\varepsilon)$. Hence, the guarantees for $T$ and $T^\star$ are off by at most a constant factor, and $T$ is an $O(\log n)$-approximate probabilistic tree embedding at every time step.

We now bound the recourse of $T$. The running minimum is nonincreasing, and every proposed weight is either $0$ or lies in $[1,4nW]$, so the rounded weight of each tree edge changes $O(\log n)$ times. Every node and edge of $T$ is created either at initialization or when a vertex changes its cluster in some $\mathcal{C}_\ell$.  By the recourse bound of \Cref{thm:mainLDD}, applied to each of the $O(\log n)$ levels, $T$ therefore has $\tilde O(n)$ expected total recourse.

For the running time, each running minimum takes constant time
per proposed update and requires no deletions when vertices
leave a cluster. Each vertex--cluster incidence generates an
initial proposed weight, which is updated whenever one of its two distance estimates changes. The total number of estimate changes is at most the running time of the SSSP data structures, and the total number of vertex--cluster incidences is $\tilde O(n)$ in expectation by the recourse bound of the LDDs. Thus, the expected total work of maintaining $T$ is $m^{1+o(1)}$.
\end{proof}

\section{Decremental LDD and Tree Embedding}

\paragraph{Assumptions and Notation.}
Fix one of the scales $D$ of \Cref{thm:tree-embedding}. Since $D<nW\le2^J$, $\phi=D/\Gamma$ is one of the precisions of \Cref{thm:catalogue} below.
As in the incremental case, we never use in this section that the order of the centers is random, we write $c_i\coloneqq\pi(i)$ for the center at position $i$, and we assume that every center radius $R_i$ lies in $[0,100D\log n]$, which holds with high probability.
We use $s(i)$ and the anchors $\mu_s$ of \Cref{def:epochImproving}, dropping the superscript $(t)$ when referring to the current graph, and set $\widehat\mu_0\coloneqq0$.
Throughout, we assume that $n$ is sufficiently large.

\paragraph{Overview.}
We follow the structure of the incremental algorithm: for each center $c_i$, we maintain a growing set $S_i$ of relevant vertices, the \emph{candidate set} of $c_i$, together with the initial set $X_{i,0}$ and the blur stages, and we only work on $S_i$. The difficulty is that $S_i$ grows while $G$ undergoes deletions. Adding vertices and edges to a decremental SSSP data structure can decrease distances, so we cannot use \Cref{thm:partially-dynamic-sssp} as a black box. Instead, we run monotone Even--Shiloach (MES) on a collection of hopsets of~\cite{henzinger2018decremental}, common for all centers $c_i$.

In \Cref{sec:hopset-mes}, we review the properties of hopsets and MES processes and describe how to maintain a useful collection of hopset graphs. To represent the vertices outside $S_i$ implicitly, we add a cap edge from the root to every vertex, whose weight is determined by the anchor estimate $\widehat\mu$. As we show in \Cref{sec:main-search,sec:maintaining-blur}, each vertex outside $S_i$ has label equal to its cap and therefore does not need to be stored explicitly. Next, in \Cref{sec:decremental-ldd-correctness}, we show correctness by proving that the maintained clustering is the output of an execution of \Cref{alg:blurry-exp-ckr}. Finally, in \Cref{sec:decr-recourse-runtime}, we combine these ingredients to obtain the decremental LDD of \Cref{thm:mainLDD}, and in \Cref{sec:decr-tree}, the decremental tree embedding of \Cref{thm:mainTree}.

\subsection{Hopset Collection and Properties of MES Processes}
\label{sec:hopset-mes}

\paragraph{The MES process.}
Let $H=(H^{(t)})_t$ be a dynamically changing graph on a fixed set of $n$ vertices with a fixed root $s$. Edge weights $h(e)$ are positive integers, except that edges incident
to the root may have weight zero. For an integer cutoff $\Lambda\ge0$,
the process $\operatorname{MES}(H,s,\Lambda)$ maintains labels
$x(v)\in\{0,\ldots,\Lambda\}\cup\{\infty\}$.
Let $\clip_\Lambda(z)=z$ for $z\le \Lambda$ and $\infty$ otherwise,
and $\min\varnothing=\infty$. Initially,
$x(v)=\clip_\Lambda(\dist_{H^{(0)}}(s,v))$, and $x(s)=0$ throughout.
Each batch of updates is processed insertion first: insertions are stored without
decreasing any label, and then deletions and weight increases are processed
by repeatedly applying
\begin{equation}\label{eq:mes}
 x(v)\leftarrow
 \clip_\Lambda\!\left(\max\left\{x(v),
       \min_{e=uv}\{x(u)+h(e)\}\right\}\right)
 \quad(v\ne s)
\end{equation}
until no label changes.
The labels are nondecreasing and, after each batch, satisfy
\begin{equation}\label{eq:mes-inequality}
     x(v)\ge\min_{e=uv}\{x(u)+h(e)\}\quad(v\ne s).
\end{equation}
Consequently, labels never fall below the current root distances in $H$.

Let $\operatorname{upd}(H)$ be the initial number of edges plus
the total number of edge insertions, deletions, and weight increases.
The MES process can be implemented in total work
\begin{equation}\label{eq:mes-work}
 \Oh\!\left(n+(\Lambda+1)\operatorname{upd}(H)\right).
\end{equation}

For a graph with weights in $\phi\mathbb Z_{>0}$, write $H/\phi$
for the same graph with weights divided by $\phi$, and call $\phi x(v)$ the \emph{rescaled labels} of an MES process on $H/\phi$.

\paragraph{Maintaining a hopset.}
Our only black box for decremental distances is the following hopset of~\cite[Propositions~4.1 and~5.1]{henzinger2018decremental}, see also~\cite{bernstein2021deterministic}: a dynamic graph whose edge weights are multiples of a chosen precision $\psi$ and dominate the distances in $G$, on which an MES process with a bounded cutoff maintains approximate distances from every source up to a chosen range $R^*$.

\begin{theorem}[\cite{henzinger2018decremental}]
\label{thm:hopset}
Let $G=(G^{(t)})_t$ be initially connected, on $n$ vertices and initially $m$
edges, with integer lengths in $[1,W]$, and undergoing an oblivious sequence of edge deletions.
Let $0<\eta\le1/8$, with $\eta^{-1}=(\log n)^{O(1)}$.
Fix one rounding precision $\psi>0$ and one range $R^*>0$, with polynomially bounded magnitudes and reciprocals, such that
\begin{equation}\label{eq:hopset-scales}
 R^*\ge\frac{\psi\log n}{\eta}.
\end{equation}

For some deterministic parameter
\[
  1 \le A\le\exp(O(\sqrt{\log n\log\log n})),
\]
independent of $\psi,R^*$,
there exists a randomized algorithm maintaining a dynamic graph
$\overline H=(\overline H^{(t)})_t$ on $V$ with positive nondecreasing edge weights satisfying
\begin{equation}\label{eq:ordinary-domination}
 \overline W^{(t)}(e)\in\psi\mathbb Z_{>0},\quad
 \overline W^{(t)}(uv)\ge \dist_{G^{(t)}}(u,v).
\end{equation}
Edges may be inserted or deleted and every change is reported.

The algorithm provides an integer cutoff $\Lambda$ such that for every source $s$, the process
$\operatorname{MES}(\overline H/\psi,s,\Lambda)$ with rescaled labels $\overline Z^{(t)}_{s}=\psi x^{(t)}_{s}$
satisfies
\begin{equation}\label{eq:ordinary-accuracy}
 \dist_{G^{(t)}}(s,v)\le\overline Z^{(t)}_{s}(v)
 \le(1+3\eta)\dist_{G^{(t)}}(s,v)+A\psi
 \quad\text{if }\dist_{G^{(t)}}(s,v)\le R^*.
\end{equation}
The lower bound holds for all vertices.
Writing $T_{\mathrm{hopset}}$ for the total work to maintain the hopset
and report its changes, including initialization,
\begin{equation}\label{eq:ordinary-work}
 \E[T_{\mathrm{hopset}}+\operatorname{upd}(\overline H)]\le m^{1+o(1)}.
\end{equation}
\end{theorem}

\paragraph{The padded hopset collection.}
We invoke \Cref{thm:hopset} once for each of the $O(\log n)$ precisions $\phi_j=2^j/\Gamma$, since the blur stages require finer precisions than the candidate-set process. The only addition is a padding trick: we inflate every edge weight slightly, so that the weight of a hopset edge exceeds the distance between its endpoints by at least $16\phi_j$. Our caps will be rounded $1$-Lipschitz functions of the distances in $G$, so after padding, every hopset edge is longer than the difference of the caps at its endpoints, with room to spare. Consequently, a label that equals its cap can never pull the label of a neighbor below that neighbor's cap, which is what allows us to represent every label outside the candidate sets by its cap.

\begin{theorem}[A collection of padded hopset graphs]
\label{thm:catalogue}
Let $G=(G^{(t)})_t$ satisfy \Cref{thm:hopset}'s graph assumptions.
Set
\[
 \varepsilon_H=(\log n)^{-4},\quad
 \Gamma=2^{\lceil(\log_2 n)^{2/3}\rceil},\quad
 J=\lceil\log_2(4nW)\rceil,
\]
and, for $0\le j\le J$, put
\[
 \phi_j=\frac{2^j}{\Gamma},\quad
 R^*_j=C_*\Gamma\phi_j\log n
\]
for a fixed absolute constant $C_*\ge200$.
For some $B=\exp(O(\sqrt{\log n\log\log n}))$,
we can maintain a hopset collection $H_j=(H^{(t)}_j)_t$ on $V$ such that:
\begin{enumerate}[label=(\roman*),leftmargin=*]
\item
Each edge has a positive
weight $W^{(t)}_{j}(e)\in\phi_j\mathbb Z$ satisfying
\begin{equation}\label{eq:padding}
 W^{(t)}_{j}(uv)\ge \dist_{G^{(t)}}(u,v)+16\phi_j.
\end{equation}
While an edge is present, its weight can only increase.

\item
For every source $s$, running
$\operatorname{MES}(H_j/\phi_j,s,\Lambda_j)$ for some integer cutoff $\Lambda_j$
yields rescaled labels $Z^{(t)}_{s,j}=\phi_j x^{(t)}_{s,j}$ with $Z^{(t)}_{s,j}(v)\ge\dist_{G^{(t)}}(s,v)$ for all $v$, and
\begin{equation}\label{eq:catalogue-accuracy}
 Z^{(t)}_{s,j}(v)
 \le(1+3\varepsilon_H)\dist_{G^{(t)}}(s,v)+B\phi_j
 \quad\text{if }\dist_{G^{(t)}}(s,v)\le R^*_j.
\end{equation}

\item
All graph changes are reported. Let $T_{\mathrm{hopsets}}$ denote
the total work to maintain the collection, including initialization.
\begin{equation}\label{eq:catalogue-work}
 \E\!\left[T_{\mathrm{hopsets}}
       +\sum_{j=0}^J\operatorname{upd}(H_j)\right]\le m^{1+o(1)}.
\end{equation}
\end{enumerate}
\end{theorem}

\begin{proof}
Let $\eta=\varepsilon_H/8$, $M=\lceil16/\eta\rceil$, and $B=(M+16)(A+1)$, where $A=A(n,\eta)$ is supplied by \Cref{thm:hopset}; its bound implies the claimed size of $B$. For each $0\le j\le J$, invoke \Cref{thm:hopset} with $\psi_j=M\phi_j$ and $R^*=R^*_j$, which satisfies \eqref{eq:hopset-scales} since $R^*_j\eta/(\psi_j\log n)=C_*\Gamma\eta/M\to\infty$. Write $\overline H_j$, $\overline W^{(t)}_{j}$, and $\overline\Lambda_j$ for the returned graph, weights, and cutoff. Let $H_j$ have the same edges with weights $W^{(t)}_{j}(e)=(1+\frac{16}{M})\overline W^{(t)}_{j}(e)$, and set $\Lambda_j=(M+16)\overline\Lambda_j$.

Since $\overline W^{(t)}_{j}(e)$ is a positive multiple of $\psi_j=M\phi_j$, the weight $W^{(t)}_{j}(e)=\overline W^{(t)}_{j}(e)+\frac{16}{M}\overline W^{(t)}_{j}(e)$ is a positive multiple of $\phi_j$ and, for $e=uv$, at least $\dist_{G^{(t)}}(u,v)+16\phi_j$ by \eqref{eq:ordinary-domination}. This proves (i).

The integer weights and the cutoff of $\operatorname{MES}(H_j/\phi_j,s,\Lambda_j)$ are exactly $M+16$ times those of $\operatorname{MES}(\overline H_j/\psi_j,s,\overline\Lambda_j)$, and every operation in \eqref{eq:mes} commutes with scaling, so the labels of the former are $M+16$ times the labels of the latter, i.e., $Z^{(t)}_{s,j}=(1+\frac{16}{M})\overline Z^{(t)}_{s,j}$. Since $1\le1+\frac{16}{M}\le1+\eta$ and $(1+\eta)(1+3\eta)\le1+\varepsilon_H$, \eqref{eq:ordinary-accuracy} gives
\[
 \dist_{G^{(t)}}(s,v)\le Z^{(t)}_{s,j}(v)
 \le(1+\varepsilon_H)\dist_{G^{(t)}}(s,v)+(M+16)A\phi_j
 \quad\text{if }\dist_{G^{(t)}}(s,v)\le R_j^*,
\]
where the lower bound holds for all $v$. This proves (ii).

Finally, the scaling preserves the update sequence, so $\operatorname{upd}(H_j)=\operatorname{upd}(\overline H_j)$, and summing \eqref{eq:ordinary-work} over the $J+1=O(\log n)$ invocations proves (iii).
\end{proof}

\paragraph{Properties of MES processes.}
For the next three claims fix one precision and write
\[
 \phi=\phi_j,\quad H=H_j,\quad W=W_j,\quad
 Z_s=Z_{s,j},\quad R^*=R_j^*.
\]
For source set $P$ and finite caps $b:V\to\phi\mathbb Z_{\ge0}$,
let $H_{P,b}$ be $H$ with a new root $q$, zero edges to $P$,
and cap edges $qv$ of weight $b(v)$.
Parallel root edges are allowed.
For any integer cutoff $\Lambda\ge0$, we call $\operatorname{MES}(H_{P,b}/\phi,q,\Lambda)$ the \emph{full process}. Our algorithms store labels and all incident edges only for the vertices of a set $S\subseteq V$ and represent every label outside $S$ by its cap; they process each batch insertion first, as the full process does, but perform relaxations only at vertices of $S$, using all their incident edges. We call this the \emph{restricted process} on $S$.
Call a label vector $z$ \emph{finished} for $H_{P,b}$ if it is zero on $P$ and no relaxation \eqref{eq:mes} with cutoff $\Lambda$ increases any of its labels; in particular, every finite entry of a finished vector is at most $\phi\Lambda$, since clipping would otherwise increase it.

\begin{claim}[Domination]\label{clm:domination}
Let $\widetilde d^-$ and $\widetilde d^+$ be the rescaled labels of $\operatorname{MES}(H_{P,b}/\phi,q,\Lambda)$ before and after a batch of updates. If $z$ is finished for the updated graph and $\widetilde d^-\le z$, then $\widetilde d^+\le z$.
\end{claim}

\begin{proof}
Insertion-first processing ensures that every edge of the updated graph is present, with weight at most its updated weight, throughout the relaxations of the batch. Initially the labels are at most $z$. If this holds before a relaxation at $v$, its relaxation minimum is at most the minimum of the updated graph evaluated at $z$, which is at most $z(v)$ because $z$ is finished. Taking the maximum with the current label preserves the bound by $z(v)$, and clipping cannot break it because $z(v)\le\phi\Lambda$ or $z(v)=\infty$. Induction over the relaxations gives $\widetilde d^+\le z$.
\end{proof}

We now show that the full process maintains approximate distances from the source set $P$, truncated at the caps.
\begin{claim}[Capped MES labels]\label{clm:capped-mes}
Let $P$ be nonempty and decrease over updates, let the caps be nondecreasing with $W(uv)\ge|b(u)-b(v)|$, and let $\Lambda\ge0$ be a fixed integer cutoff with $b^{(t)}(v)\le\phi\Lambda$ for all $t,v$. Then the rescaled labels $\widetilde d$ of $\operatorname{MES}(H_{P,b}/\phi,q,\Lambda)$ satisfy
\begin{equation}\label{eq:capped-mes-comparison}
 \min\{\dist_G(P,v),b(v)\}\le \dist_{H_{P,b}}(q,v)=\min\{\dist_H(P,v),b(v)\}
 \le\widetilde d(v)\le b(v)
\end{equation}
and
\begin{equation}\label{eq:source-set-comparison}
 \widetilde d(v)\le(1+3\varepsilon_H)\dist_G(P,v)+B\phi
 \quad\text{if }\dist_G(P,v)\le R^*.
\end{equation}
\end{claim}

\begin{proof}
We first compute the root distances. A shortest $q$--$v$ path in $H_{P,b}$ uses exactly one root edge, and the only useful cap edge is $qv$ itself, since a path starting with a cap edge $qu$ has weight at least $b(u)+\dist_H(u,v)\ge b(v)$ by $W(xy)\ge|b(x)-b(y)|$. So the path either is the cap edge $qv$, of weight $b(v)$, or starts with a zero edge to a nearest source, of weight $\dist_H(P,v)$; hence $\dist_{H_{P,b}}(q,v)=\min\{\dist_H(P,v),b(v)\}$. Moreover, $\dist_H(P,v)\ge\dist_G(P,v)$ since every hopset edge satisfies $W(uv)\ge\dist_G(u,v)$ by~\eqref{eq:padding}. This proves the first two relations in \eqref{eq:capped-mes-comparison}, and the third holds since MES labels never fall below root distances.

For the upper bounds, we compare with $Z_P\coloneqq\min_{p\in P}Z_p$, the best estimate among the fixed-source processes of \Cref{thm:catalogue}, and show that $\widetilde d\le z\coloneqq\min\{Z_P,b\}$ at all times. By \Cref{clm:domination}, it suffices that $z$ is finished, nondecreasing, and above the initial labels. It is zero on $P$ because $Z_p(p)=0$, and at most $\phi\Lambda$ because $b$ is. For $v\notin P$, choosing $p$ with $Z_P(v)=Z_p(v)$ and using \eqref{eq:mes-inequality} for $Z_p$,
\[
 \min_{uv\in H}(Z_P(u)+W(uv))
 \le\min_{uv\in H}(Z_p(u)+W(uv))
 \le Z_p(v)=Z_P(v),
\]
so the relaxation minimum evaluated at $z$ is at most $\min\{Z_P(v),b(v)\}=z(v)$, while on $P$ it is $0=z(v)$ via the zero edges; hence $z$ is finished. It is nondecreasing because each $Z_p$ is, $P$ only shrinks, and the caps are nondecreasing. Initially, $\widetilde d=\dist_{H_{P,b}}(q,\cdot)=\min\{\dist_H(P,\cdot),b\}\le z$, since each $Z_p$ is at least the root distances $\dist_H(p,\cdot)$ of its own process. Thus $\widetilde d\le\min\{Z_P,b\}$, which gives $\widetilde d\le b$, and for $\dist_G(P,v)\le R^*$, choosing $p\in P$ with $\dist_G(p,v)=\dist_G(P,v)$ and applying \eqref{eq:catalogue-accuracy} to $Z_p$ gives \eqref{eq:source-set-comparison}.
\end{proof}

We now show that the restricted process reproduces the full process whenever every label outside $S$ equals its cap, which is the invariant that our algorithms maintain.
\begin{claim}[Restricted processes]
\label{clm:implicit-mes}
Let $S\subseteq V$ be arbitrary.
Let $\widetilde d^-,\widetilde d^+$ be the rescaled
labels of $\operatorname{MES}(H_{P,b}/\phi,q,\Lambda)$ before and after
a batch, and let $b^+$ be the updated caps.
If
\[
 \widetilde d^+(v)=b^+(v)\quad\text{for every }v\in V\setminus S,
\]
then the restricted process on $S$, started from the labels $\widetilde d^-$ inside $S$, produces $\widetilde d^+$.
\end{claim}

\begin{proof}
The restricted process starts between $\widetilde d^-$ and $\widetilde d^+$,
because outside $S$ we assign $b^+=\widetilde d^+$.
Relaxations inside $S$ preserve these bounds since $\widetilde d^+$ is
finished. At termination, the resulting labels are finished
everywhere: inside $S$ no relaxation increases them, while
outside $S$ each label equals its cap, which is a relaxation
candidate. Source labels remain zero.
The resulting vector is therefore a finished vector above
$\widetilde d^-$ and at most $\widetilde d^+$.
By \Cref{clm:domination}, it equals $\widetilde d^+$.
\end{proof}

\subsection{Maintaining \texorpdfstring{$S_i$}{Si} and \texorpdfstring{$X_{i,0}$}{Xi,0}}
\label{sec:main-search}

Fix the center index $i$ for this and the next subsection and suppress
its index. Write
\[
 \begin{gathered}
 c=c_i,\quad R=R_i,\quad
 \mu=\mu_{s(i)},\quad \widehat\mu=\widehat\mu_{s(i)},\\
 \phi=\frac D\Gamma,\quad
 \kappa=\frac D{100}.
 \end{gathered}
\]

\Cref{lem:partially-dynamic-anchors}, applied to the ordering $c_1,\dots,c_n$, guarantees that we can maintain anchor estimates $\mu\le\widehat\mu\le\mu+\delta_D$, where $\delta_D=D/(100\Gamma)=\phi/100$. Both $\mu$ and $\widehat{\mu}$ are nondecreasing,
and $\mu$ is $1$-Lipschitz in $\dist_G$. Write $H=H_\phi$ for the padded hopset graph maintained by \Cref{thm:catalogue} at precision $\phi$, and $W=W_\phi$ for its edge weights.

Recall that our goal is to spend no computation on vertices that are far from being improving, i.e., far from lying in $\mathcal{A}_i$. To this end, we assign every vertex a cap depending on the anchor estimate $\widehat\mu$, chosen below the distance from $c$ at which a vertex stops being improving, and we consider a hypothetical full process that computes, for every vertex, approximately the minimum of its distance from $c$ and its cap. In practice, we explicitly maintain only the vertices whose label can be attained without their cap edge; the label of every other vertex equals its cap and need not be stored.

\paragraph{The full process.}
Define the caps
\begin{equation}\label{eq:shell-cap}
 g(v)=\phi\left\lceil
 \frac{[R+\widehat\mu(v)+3D/4]_+}{\phi}
 \right\rceil.
\end{equation}
Let $H_{c,g}$ be $H$ with a new root $q$, a zero-weight
edge $qc$, and a cap edge $qv$ of weight $g(v)$ for every $v\in V$.
We consider the full process
\[
 \operatorname{MES}(H_{c,g}/\phi,q,\Lambda_{\mathrm{cap}}),
 \quad \Lambda_{\mathrm{cap}}=\left\lceil\frac{R+D}{\phi}\right\rceil.
\]
Its rescaled labels $\widetilde d$ define
\begin{equation}\label{eq:shell-sets}
 X_0=\{v:\widetilde d(v)\le R\},\quad
 Y_0=X_0\cap B_G(c,R).
\end{equation}
Note that $c\in Y_0$ since $\widetilde d(c)=0$. The set $Y_0$, like the sets $Y_k$ of the next subsection, is used only in the analysis.
After an edge deletion from $G$, the full process receives the updates of the hopset collection as one batch, keeping the old caps, and then the new caps in further batches: we interpolate linearly from the old to the new caps, rounding upward to multiples of $\phi$, such that each rounded cap increases by at most $\phi$ per batch.

\begin{lemma}[Full candidate-set process]\label{lem:shell-full}
After initialization and each processed edge deletion from $G$:
\begin{enumerate}[label=(\roman*),leftmargin=*]
\item Caps are nondecreasing and satisfy
\begin{equation}\label{eq:shell-feasibility}
 W(uv)\ge |g(u)-g(v)|+8\phi.
\end{equation}

\item $X_0$ decreases over deletions, and
\begin{equation}\label{eq:shell-sandwich}
 \min\{\dist_G(c,v),g(v)\}
 \le\widetilde d(v)\le\min\{\dist_G(c,v)+\kappa,g(v)\}.
\end{equation}

\item $Y_0$ decreases over deletions, and
\begin{align}
 B_G(c,R-\kappa)&\subseteq Y_0\subseteq B_G(c,R),
 \label{eq:shell-ball}\\
 X_0\setminus Y_0
 &\subseteq\{v:\mu(v)\le-3D/4\}.
 \label{eq:shell-extra}
\end{align}
\end{enumerate}
\end{lemma}

\begin{proof}
\noindent\textbf{(i)}\quad
Let $\mu'$ be the old or the new exact anchor; both are $1$-Lipschitz in the updated metric, since distances only increase. Hence $f'(v)=[R+\mu'(v)+3D/4]_+$ is $1$-Lipschitz, and the corresponding caps satisfy $0\le g'(v)-f'(v)<\delta_D+\phi$ by the anchor error and the rounding, so $|g'(u)-g'(v)|\le\dist_G(u,v)+\delta_D+\phi$. An interpolated cap is a convex combination of the old and the new caps, rounded up by less than $\phi$, so every cap in use satisfies $|g(u)-g(v)|\le\dist_G(u,v)+\delta_D+2\phi$. Since $\delta_D+2\phi<8\phi$, the padding guarantee \eqref{eq:padding} gives
\[
 W(uv)\ge\dist_G(u,v)+16\phi\ge|g(u)-g(v)|+8\phi.
\]
Caps are nondecreasing because $\widehat\mu$ is nondecreasing.

\medskip
\noindent\textbf{(ii)}\quad
By the definition of MES, labels only increase, so $X_0$ decreases.
Since $\widehat\mu\le\mu+\delta_D\le\delta_D$, we have
\[
 g(v)\le R+3D/4+\delta_D+\phi\le R+D\le\phi \Lambda_{\mathrm{cap}},
\]
so the fixed cutoff suffices.
\Cref{clm:capped-mes} gives
$\min\{\dist_G(c,v),g(v)\}\le\widetilde d(v)\le g(v)$, and for
$\dist_G(c,v)\le R+D\le R_\phi^*$, together with our parameter choices,
\begin{equation*}
\begin{aligned}
 \widetilde d(v)-\dist_G(c,v)
 &\le 3\varepsilon_H \dist_G(c,v)+B\phi\\
 &\le 3\varepsilon_H(R+D)+B\phi\\
 &\le D\left(3\varepsilon_H(100\log n+1)+B/\Gamma\right)
 \le \kappa.
\end{aligned}
\end{equation*}
For $\dist_G(c,v)>R+D$, we instead have
$\widetilde d(v)\le g(v)\le R+D<\dist_G(c,v)$.
Together, these prove \eqref{eq:shell-sandwich}.

\medskip
\noindent\textbf{(iii)}\quad
$Y_0=X_0\cap B_G(c,R)$ decreases because $X_0$ decreases and distances only increase.
By \eqref{eq:shell-sandwich}, if $\dist_G(c,v)\le R-\kappa$, then
\[
 \widetilde d(v)\le \dist_G(c,v)+\kappa\le R,
\]
so $v\in X_0\cap B_G(c,R)=Y_0$; the outer inclusion in \eqref{eq:shell-ball} holds by definition.

To prove \eqref{eq:shell-extra}, let $v\in X_0\setminus Y_0$. Then $\dist_G(c,v)>R$, and \eqref{eq:shell-sandwich} gives
\begin{equation*}
 \min\{\dist_G(c,v),g(v)\}\le\widetilde d(v)\le R<\dist_G(c,v),
\end{equation*}
which forces $g(v)\le R$. Hence
\begin{equation*}
 R\ge g(v)\ge R+\mu(v)+3D/4
 \quad\Longrightarrow\quad \mu(v)\le-3D/4.\qedhere
\end{equation*}
\end{proof}

\paragraph{The restricted process.}
We maintain the candidate set $S=S_i$, which only grows. We initialize $S$ by running Dijkstra from $c$ in $H$, exploring and adding to
$S$ exactly the vertices whose distance is at most their cap, with that
distance as their label. The center $c$ always lies in $S$. After every change of the stored labels, we repeatedly promote vertices $v\notin S$ with
\begin{equation}\label{eq:shell-promotion}
 \widetilde d(u)+W(uv)\le g(v)
 \quad\text{for some }u\in S.
\end{equation}
Promoting $v$ means that we add $v$ to $S$, store its current cap $g(v)$ as its label, and add all hopset edges incident to $v$ to the process.

The restricted process receives the same batches as the full process and performs all promotions after each of them; after the last batch of an edge deletion, it updates the stored set $X_0\cap S$.

\begin{lemma}[Restricted candidate-set process]\label{lem:shell-restricted}
After initialization and each processed edge deletion from $G$:
\begin{enumerate}[label=(\roman*),leftmargin=*]
\item For $v\notin S$, the full process satisfies $\widetilde d(v)=g(v)$, and the restricted process reproduces the full process.

\item For $v\notin S$,
\begin{equation}\label{eq:shell-exterior}
 \dist_G(c,v)\ge R+\mu(v)+3D/4-\kappa,
\end{equation}
and
\begin{equation}\label{eq:shell-omission}
 X_0\setminus S\subseteq\{v:\mu(v)\le-3D/4\}.
\end{equation}

\item Whenever a vertex $v\ne c$ is added to $S$, it lies in the set $\mathcal{A}_i$ of \Cref{def:epochImproving} at that time.
\end{enumerate}
\end{lemma}

\begin{proof}
\noindent\textbf{(i)}\quad
By \eqref{eq:shell-feasibility}, the initial Dijkstra computes the exact root distances.
With fixed caps, full-process labels outside $S$ remain at their caps.
For a cap increase $g^-\to g^+$, we claim that
\[
 \widetilde d^-(u)+W(uv)\ge g^-(v)+\phi\ge g^+(v)
 \qquad(v\notin S,\ uv\in H).
\]
To see this, if $u\in S$, then $v$ does not satisfy the promotion rule \eqref{eq:shell-promotion}, so $\widetilde d^-(u)+W(uv)>g^-(v)$, which gives the first inequality since labels, weights and caps are multiples of $\phi$. If $u\notin S$, then $\widetilde d^-(u)=g^-(u)$, and \eqref{eq:shell-feasibility} gives $\widetilde d^-(u)+W(uv)\ge g^-(v)+8\phi$. The second inequality holds since each cap increases by at most $\phi$ per batch.
Labels only increase, while the cap edge gives exactly $g^+(v)$,
so the full process assigns this value outside $S$. This proves $\widetilde d(v)=g(v)$ for $v\notin S$, and
\Cref{clm:implicit-mes} therefore shows that the restricted process
reproduces the full process. Promotions store $g(v)$, which is already the
full-process label.

\medskip
\noindent\textbf{(ii)}\quad
For $v\notin S$, part~(i), the cap formula and \eqref{eq:shell-sandwich} give
\[
 R+\mu(v)+3D/4
 \le g(v)=\widetilde d(v)\le \dist_G(c,v)+\kappa,
\]
which proves \eqref{eq:shell-exterior}. If moreover $v\in X_0$, then $g(v)=\widetilde d(v)\le R$, and the left inequality of the display gives $\mu(v)\le-3D/4$, which proves \eqref{eq:shell-omission}.

\medskip
\noindent\textbf{(iii)}\quad
Suppose vertex $v$ is promoted because of its neighbor $u$. By the promotion rule and \eqref{eq:shell-feasibility},
\begin{equation*}
 \widetilde d(u)
 \le g(v)-W(uv)
 \le g(v)-|g(u)-g(v)|-8\phi
 \le g(u)-8\phi
 < g(u).
\end{equation*}
By \eqref{eq:shell-sandwich}, $\widetilde d(u)<g(u)$ implies
$\dist_G(c,u)\le\widetilde d(u)$. Hence
\begin{equation*}
 \dist_G(c,v)
 \le \dist_G(c,u)+\dist_G(u,v)
 \le\widetilde d(u)+W(uv)
 \le g(v).
\end{equation*}
During interpolation, $g(v)$ is at most its new value.
Since $g(v)>0$, the cap formula and the anchor error bound give
\begin{equation*}
 \dist_G(c,v)-R
 \le g(v)-R
 \le\mu(v)+3D/4+\delta_D+\phi
 \le\mu(v)+D.
\end{equation*}
Thus $v\in\mathcal{A}_i$ at the time of promotion.
At initialization, the initialization rule also gives
$\dist_G(c,v)\le \dist_H(c,v)\le g(v)$, so the same argument applies.
\end{proof}

\subsection{Maintaining Blurry Ball Growing}
\label{sec:maintaining-blur}

We set
\begin{equation}\label{eq:blur-radii}
 \alpha=\frac1{2\log n},\quad \sigma=\frac D{20},\quad
 K=\left\lfloor\frac{\log\sigma}{\log(1/\alpha)}\right\rfloor+1,
 \quad r_k\sim\operatorname{Unif}[0,\alpha^{k-1}\sigma].
\end{equation}
The radii are independent and fixed throughout the deletion sequence.
For $D<20$, we have $\sigma<1$, so $K=0$ and we omit blur; in the rest of this subsection, we assume $D\ge20$.
Blur requires additive error proportional to $r_k$, so stage $k$ uses a finer rounding precision.
When $r_k\ge1$, we choose
\begin{equation}\label{eq:blur-slope-grid}
 \zeta_k=\min\left\{1,\frac{10Kr_k}D\right\},
 \quad
 \zeta_k\phi\le\phi_k<2\zeta_k\phi,
\end{equation}
where $\phi_k$ is the smallest available rounding precision at least
$\zeta_k\phi$ that is provided by \Cref{thm:catalogue}.

We use deterministic thresholds, shared by all centers, with
\begin{equation}\label{eq:blur-total-budget}
 \frac D2 = \theta_1\ge \theta_2\ge\cdots\ge \theta_{K+1}>\frac D3.
\end{equation}
We fix their values in~\eqref{eq:blur-thresholds} below.

\paragraph{The full processes.}
We use the sets $X_0,Y_0$ from the preceding subsection.
In stage $k$ with $r_k\ge1$, we use the hopset graph $H_{\phi_k}$,
zero-weight root edges to every vertex of $X_{k-1}$, and cap edges
of weight
\begin{equation}\label{eq:blur-cap}
 b_k(v) = \phi_k \left\lfloor \frac{\zeta_k\,[\hat\mu(v) - \delta_D + \theta_k]_+}{\phi_k} \right\rfloor.
\end{equation}
Let $H_{X_{k-1},b_k}$ be obtained from $H_{\phi_k}$ by adding
a new root $q$, a zero-weight edge $qv$ for every $v\in X_{k-1}$,
and a cap edge $qv$ of weight $b_k(v)$ for every $v\in V$.
Both root edges are kept when $v\in X_{k-1}$.

We consider the full process
\[
 \operatorname{MES}(H_{X_{k-1},b_k}/\phi_k,q,\Lambda_{\mathrm{cap},k}),
 \quad \Lambda_{\mathrm{cap},k}=\left\lceil\frac{\zeta_kD}{2\phi_k}\right\rceil.
\]
With rescaled labels $\widetilde d_k$, define
\begin{equation}\label{eq:blur-X-definition}
 X_k=\{v:\widetilde d_k(v)\le r_k\},\quad
 Y_k=X_k\cap B_G(Y_{k-1},r_k).
\end{equation}
If $r_k<1$, we simply set $X_k=X_{k-1}$ and $Y_k=Y_{k-1}$, and
maintain no process for stage $k$.
After each edge deletion from $G$, the stages are updated in increasing order of $k$, after the candidate-set process has finished its updates. Stage $k$ receives as one batch the changes of the hopset graph, the removal of the zero-weight edges of the vertices that left $X_{k-1}$, and the increases of the caps.

\begin{lemma}[Full blur processes]\label{lem:blur-full}
After initialization and each processed edge deletion from $G$:
\begin{enumerate}[label=(\roman*),leftmargin=*]
\item Caps are nondecreasing and
\begin{align}
 W_{\phi_k}(uv)&\ge|b_k(u)-b_k(v)|+8\phi_k,
 \label{eq:blur-feasibility}\\
 b_k(v)\le r_k
 &\quad\Longrightarrow\quad
 \mu(v)\le-\theta_{k+1}.
 \label{eq:blur-cap-trigger}
\end{align}

\item Every $X_k$ decreases over deletions,
$X_{k-1}\subseteq X_k$ at any fixed time, and
\begin{equation}\label{eq:blur-sandwich}
 \min\{\dist_G(X_{k-1},v),b_k(v)\}
 \le\widetilde d_k(v)
 \le\min\left\{
 \dist_G(X_{k-1},v)+\frac{\alpha^2r_k}{4},b_k(v)
 \right\}.
\end{equation}

\item For all $1\le k\le K$,
\begin{align}
 B_G\left(Y_{k-1},\frac{r_k}{1+\alpha^2}\right)
 &\subseteq Y_k\subseteq B_G(Y_{k-1},r_k),
 \label{eq:blur-ball}\\
 Y_k&\subseteq
 B_G(c,R+D/10).
 \label{eq:blur-support}
\end{align}
At any fixed time, $Y_{k-1}\subseteq Y_k$.
For each fixed $k$, $Y_k$ decreases over edge deletions. Moreover,
\begin{equation}\label{eq:blur-extra}
 X_k\setminus Y_k
 \subseteq\{v:\mu(v)\le-\theta_{k+1}\}
 \quad(0\le k\le K).
\end{equation}

\item At any fixed time, $X_k$ and $Y_k$ depend only on blur radii $r_1,\ldots,r_k$.
\end{enumerate}
\end{lemma}

\begin{proof}
If $r_k < 1$, then $X_k = X_{k-1}$, $Y_k = Y_{k-1}$, and
$B_G(Y_{k-1}, r_k) = Y_{k-1}$ by integrality, so (50) holds and the remaining
claims are vacuous or inherited from stage $k-1$, using
$\theta_{k+1} \le \theta_k$ for (52). We henceforth assume $r_k \ge 1$.

\medskip
\noindent\textbf{(i)}\quad
Since $\zeta_k\delta_D=\zeta_k\phi/100\le\phi_k/100$,
the anchor accuracy gives
\begin{equation}\label{eq:blur-cap-error}
 0\le
 \zeta_k[\mu(v)+\theta_k]_+-b_k(v)
 \le\zeta_k\delta_D+\phi_k
 \le\frac{101}{100}\phi_k.
\end{equation}
Since $\zeta_k \le 1$, $\zeta_k[\mu+\theta_k]_+$ is $1$-Lipschitz,
so this bound and \eqref{eq:padding} give
\begin{equation*}
 |b_k(u)-b_k(v)|
 \le \dist_G(u,v)+\frac{101}{100}\phi_k
 \le W_{\phi_k}(uv)-8\phi_k.
\end{equation*}
Monotonicity follows from that of $\widehat\mu$.

If $b_k(v)\le r_k$, we have
\begin{equation*}
 \mu(v)<-\theta_k+\frac{r_k}{\zeta_k}
                  +\delta_D+\frac{\phi_k}{\zeta_k}.
\end{equation*}
By the definitions of $\zeta_k$ and $\phi_k$,
\begin{equation*}
 \frac{r_k}{\zeta_k}
 =\max\left\{r_k,\frac D{10K}\right\}
 \le\alpha^{k-1}\sigma+\frac D{10K},
 \qquad
 \delta_D+\frac{\phi_k}{\zeta_k}\le\delta_D+2\phi=:\tau.
\end{equation*}
Therefore,
\begin{equation*}
 \mu(v)<-\theta_k+\alpha^{k-1}\sigma+\frac D{10K}+\tau.
\end{equation*}
To obtain $\mu(v)\le-\theta_{k+1}$, choose
\begin{equation}\label{eq:blur-thresholds}
 \theta_{k+1}=\theta_k-\alpha^{k-1}\sigma-\frac D{10K}-\tau.
\end{equation}
This proves \eqref{eq:blur-cap-trigger}.
Since $\alpha^{k-1}\sigma$ is the deterministic upper bound on $r_k$,
these thresholds are shared by all centers.

It remains to check the stated bounds for the $\theta_k$. Recall that $\theta_1=\frac{D}{2}$.
We have $\alpha\le1/20$ and
$K\tau\le D/100$, since $K=O(\log n)$ and
$\tau=(201/100)D/\Gamma$.
Thus, for $1\le k\le K+1$,
\begin{equation*}
\begin{aligned}
 \frac D2\ge \theta_k\ge \theta_{K+1}
 &=\frac D2-\sum_{h=1}^K\alpha^{h-1}\sigma-\frac D{10}-K\tau\\
 &\ge\frac D2-\frac{\sigma}{1-\alpha}-\frac D{10}-K\tau\\
 &\ge\frac D2-\frac D{19}-\frac D{10}-\frac D{100}
 >\frac D3.
\end{aligned}
\end{equation*}

\medskip
\noindent\textbf{(ii)}\quad
By the definition of MES, labels only increase, so every $X_k$
decreases, and sources have label zero, so $X_{k-1}\subseteq X_k$.

We apply \Cref{clm:capped-mes} with the decreasing source set $X_{k-1}$. Its hypotheses hold: the caps are nondecreasing and satisfy \eqref{eq:blur-feasibility} by part~(i), and since $\widehat\mu-\delta_D\le\mu\le0$ and $0<\theta_k\le D/2$, every cap satisfies
\[
 b_k(v)\le\zeta_k\theta_k\le\zeta_kD/2,
\]
which is at most $\phi_k\Lambda_{\mathrm{cap},k}$ by the definition of $\Lambda_{\mathrm{cap},k}$. The first part of the claim, \eqref{eq:capped-mes-comparison}, gives the lower bound in \eqref{eq:blur-sandwich} and $\widetilde d_k(v)\le b_k(v)$.

It remains to show that $\widetilde d_k(v)\le\dist_G(X_{k-1},v)+\alpha^2r_k/4$. If $\dist_G(X_{k-1},v)\ge b_k(v)$, this follows from $\widetilde d_k(v)\le b_k(v)$. Otherwise, $\dist_G(X_{k-1},v)<b_k(v)\le\zeta_kD/2\le R^*_{\phi_k}$, where the last inequality holds since $\Gamma\phi_k\ge\zeta_kD$. Hence the second part of the claim, \eqref{eq:source-set-comparison}, applies, and together with the definitions of $\zeta_k$ and $\phi_k$ it gives
\begin{equation*}
\begin{aligned}
 \widetilde d_k(v)-\dist_G(X_{k-1},v)
 &\le3\varepsilon_H \dist_G(X_{k-1},v)+B\phi_k\\
 &\le\frac{3\varepsilon_H\zeta_kD}{2}
       +\frac{2B\zeta_kD}{\Gamma}\\
 &\le\left(15\varepsilon_H K+\frac{20BK}{\Gamma}\right)r_k\\
 &\le\frac{\alpha^2r_k}{4}.
\end{aligned}
\end{equation*}
The last inequality holds since
$K=O(\log n)$, $\varepsilon_H=(\log n)^{-4}$, and $\Gamma$
dominates $BK$.

\medskip
\noindent\textbf{(iii)}\quad
To prove \eqref{eq:blur-ball}, suppose
$\dist_G(Y_{k-1},v)\le r_k/(1+\alpha^2)$.
Since $Y_{k-1}\subseteq X_{k-1}$,
\eqref{eq:blur-sandwich} gives
\[
 \widetilde d_k(v)
 \le \dist_G(X_{k-1},v)+\frac{\alpha^2r_k}{4}
 \le\frac{r_k}{1+\alpha^2}+\frac{\alpha^2r_k}{4}
 \le r_k.
\]
Thus $v\in X_k\cap B_G(Y_{k-1},r_k)=Y_k$.
This proves the inner inclusion; the outer one is by definition.

For \eqref{eq:blur-support}, start with $Y_0\subseteq B_G(c,R)$ from \eqref{eq:shell-ball}. Applying the outer inclusion in \eqref{eq:blur-ball} $k$ times gives $Y_k\subseteq B_G(c,R+\sum_{h=1}^k r_h)$, and $\sum_{h=1}^k r_h\le\sum_{h\ge1}\alpha^{h-1}\sigma=\sigma/(1-\alpha)\le D/10$.

The inner inclusion in \eqref{eq:blur-ball}
gives $Y_{k-1}\subseteq Y_k$ at any fixed time.
For deletion monotonicity, $Y_0$ decreases by the preceding
subsection. Inductively, $X_k$ decreases by part~(ii), and
$B_G(Y_{k-1},r_k)$ decreases because $Y_{k-1}$ decreases
and distances only increase.
Their intersection $Y_k$ therefore decreases.

Finally, we prove \eqref{eq:blur-extra} by induction on $k$. For $k=0$, it is \eqref{eq:shell-extra}, since $\theta_1=D/2\le3D/4$. Now let $k\ge1$ and $v\in X_k\setminus Y_k$. We distinguish whether $v$ has a source of $X_{k-1}$ within distance $r_k$.

If $\dist_G(X_{k-1},v)>r_k$, then $v$ can only be in $X_k$ through its cap: \eqref{eq:blur-sandwich} gives
\[
 \min\{\dist_G(X_{k-1},v),b_k(v)\}
 \le\widetilde d_k(v)\le r_k,
\]
so $b_k(v)\le r_k$, and part~(i) gives $\mu(v)\le-\theta_{k+1}$.

Otherwise, there is a source $p\in X_{k-1}$ with $\dist_G(p,v)\le r_k$, and we bound $\mu(v)$ through $p$. Since $v\notin Y_k$, no such source lies in $Y_{k-1}$, so $p\in X_{k-1}\setminus Y_{k-1}$, and the induction hypothesis gives $\mu(p)\le-\theta_k$. By Lipschitzness,
\[
 \mu(v)\le\mu(p)+\dist_G(p,v)
 \le-\theta_k+r_k\le-\theta_{k+1},
\]
where the last inequality holds by \eqref{eq:blur-thresholds}.

\medskip
\noindent\textbf{(iv)}\quad
The process maintaining the candidate set uses no blur radii, and $\theta_k$ is deterministic.
Stage $k$ uses only its previous state, the updated preceding
stage, and its own $r_k$.
Induction over deletions and stages proves the claimed dependence.
\end{proof}

\paragraph{The restricted processes.}
In every stage, we run the restricted process on the candidate set $S=S_i$ maintained in the preceding subsection.
The source set of stage $k$ also contains the vertices of $X_{k-1}$ outside $S$, which are represented implicitly.
We initialize the stages in increasing order of $k$ using exact root distances.
The restricted process of stage $k$ receives the same batch as the full process.
When $S$ gains a vertex, we initialize its record in every stage with its previous cap
and previous source membership, and we keep each stage's previous source membership
until that stage is updated.

\begin{lemma}[Restricted blur processes]\label{lem:blur-restricted}
After initialization and each processed edge deletion from $G$:
\begin{enumerate}[label=(\roman*),leftmargin=*]
\item For $v\notin S$ and every $k$ with $r_k\ge1$, the full process satisfies $\widetilde d_k(v)=b_k(v)$, and the restricted process reproduces the full process.

\item We have
\begin{equation}\label{eq:blur-omission}
 X_k\setminus S
 \subseteq\{v:\mu(v)\le-\theta_{k+1}\}
 \quad(0\le k\le K).
\end{equation}
\end{enumerate}
\end{lemma}

\begin{proof}
By the first paragraph of the proof of \Cref{lem:blur-full}, we may assume that $r_k \ge 1$.

\medskip
\noindent\textbf{(i)}\quad
We claim that, for $v\notin S$,
\begin{equation}\label{eq:blur-exterior}
 \dist_G(X_{k-1},v)\ge[\mu(v)+\theta_k]_+\ge b_k(v).
\end{equation}
To see this, let $p\in X_{k-1}$. If $p\in Y_{k-1}$, we use two bounds: since $v\notin S$, \eqref{eq:shell-exterior} gives $\dist_G(c,v)\ge R+\mu(v)+3D/4-\kappa$, and since $Y_{k-1}\subseteq B_G(c,R+D/10)$ by \eqref{eq:shell-ball} and \eqref{eq:blur-support}, we have $\dist_G(c,p)\le R+D/10$. By the triangle inequality,
\[
 \dist_G(p,v)\ge\dist_G(c,v)-\dist_G(c,p)
 \ge\mu(v)+3D/4-\kappa-D/10
 \ge\mu(v)+\theta_k,
\]
where the last inequality uses $\theta_k\le D/2$.
If $p\notin Y_{k-1}$, then \eqref{eq:blur-extra} gives $\mu(p)\le-\theta_k$, and Lipschitzness gives the same inequality. Taking the minimum over $p\in X_{k-1}$ proves the first inequality in \eqref{eq:blur-exterior}, and the second one holds by the definition of the caps, since $\widehat\mu\le\mu+\delta_D$ and $\zeta_k\le1$.
By \eqref{eq:blur-exterior} and \Cref{lem:blur-full}(ii), the full process assigns the label $b_k(v)$ to every $v\notin S$.

At initialization, every $v\notin S$ therefore has root distance $b_k(v)$ by \eqref{eq:capped-mes-comparison}, and a shortest root path that enters $S$ from outside can be replaced by the cap edge to its first vertex in $S$ without increasing its weight, by \eqref{eq:blur-feasibility}; hence the initial Dijkstra on the stored graph computes the exact root distances.
Throughout a batch, the caps satisfy~\eqref{eq:blur-feasibility}: the old caps satisfy it for the old distances, the updated distances are at least as large, and the hopset weights satisfy~\eqref{eq:padding} for the updated distances. Hence \Cref{clm:implicit-mes} shows that the restricted process reproduces the full process, even after cap increases and source removals.
When $S$ gains a vertex $v$, its label in the full process before the batch equals its previous cap, which is zero if $v$ was a source; this is exactly the record that we initialize, so the restricted process starts from the labels of the full process.

\medskip
\noindent\textbf{(ii)}\quad
The case $k=0$ is \eqref{eq:shell-omission}, since $\theta_1=D/2\le3D/4$. For $k\ge1$, let $v\in X_k\setminus S$. If $v\notin Y_k$, then $\mu(v)\le-\theta_{k+1}$ by \eqref{eq:blur-extra}. If $v\in Y_k\setminus S$, then \eqref{eq:shell-exterior} and \eqref{eq:blur-support} give
\[
 \mu(v)\le D/10-3D/4+\kappa
 =-16D/25\le-\theta_{k+1}.\qedhere
\]
\end{proof}

\subsection{Correctness}
\label{sec:decremental-ldd-correctness}

Restore the center index $i$. Our algorithm assigns each vertex to its first explicitly stored set, i.e., it maintains the clustering $\mathcal C=\{C_i\}_i$ as the first-cover partition of $(X_{i,K}\cap S_i)_i$:
\begin{equation}\label{eq:ldd-output}
 C_i=(X_{i,K}\cap S_i)
       \setminus\bigcup_{j<i}(X_{j,K}\cap S_j).
\end{equation}
Every vertex is covered since $c_i\in S_i\cap Y_{i,0}$.

The stored sets $X_{i,k}\cap S_i$ are computed by the restricted processes on the candidate sets $S_i$, so they need not satisfy the containments of \Cref{alg:blurry-exp-ckr} with respect to balls in $G$. We therefore compare them with the sets $Y_{i,k}$ of \Cref{sec:main-search,sec:maintaining-blur}. We first verify that the sets $Y_{i,k}$ are computed by an execution of \Cref{alg:blurry-exp-ckr} on the current graph that uses the same permutation $\pi$, the same radii $\vec R$, and the same blur radii $\{\vec r_i\}_i$. By \eqref{eq:shell-ball} and $c_i\in Y_{i,0}$, we have
\[
B_G\bigl(c_i,\max\{0,R_i-D/100\}\bigr)\subseteq Y_{i,0}\subseteq B_G(c_i,R_i),
\]
as required for the initial set in \Cref{alg:blurry-exp-ckr}. By \Cref{lem:blur-full}(iii), each $Y_{i,k}$ satisfies the containment required for the $k$-th set in \Cref{alg:blur}, and by \Cref{lem:blur-full}(iv), it depends on the blur radii only through $r_{i,1},\dots,r_{i,k}$. Finally, for $D<20$, we have $K=0$, which matches omitting blur. Thus, the sets $Y_{i,k}$ are indeed computed by such an execution, and its output is the first-cover partition of $(Y_{i,K})_i$. The following lemma shows that this partition coincides with \eqref{eq:ldd-output}.

\begin{lemma}[First-cover equality]
\label{lem:ldd-firstcover}
After initialization and each processed edge deletion from $G$,
\[
 \operatorname{firstcover}((X_{i,K}\cap S_i)_i)
 =\operatorname{firstcover}((Y_{i,K})_i).
\]
\end{lemma}
\begin{proof}
Write $A_i\coloneqq\bigcup_{j\le i}Y_{j,K}$. We first show that
\begin{equation}\label{eq:ldd-correspondence}
 X_{i,K}\setminus(Y_{i,K}\cap S_i)\subseteq A_{i-1}
\end{equation}
for every $i\in[n]$, i.e., every vertex of $X_{i,K}$ that lies outside $Y_{i,K}$ or outside $S_i$ belongs to an earlier $Y_{j,K}$.
By \eqref{eq:blur-extra}, \eqref{eq:blur-omission} and \eqref{eq:blur-total-budget}, every $v\in X_{i,K}\setminus(Y_{i,K}\cap S_i)$ satisfies $\mu_{s(i)}(v)\le-\theta_{K+1}<-D/3$; for $D<20$, where $K=0$, this follows directly from \eqref{eq:shell-extra} and \eqref{eq:shell-omission}. For $i=1$, no such $v$ exists because $\mu_0=0$. Otherwise, by the definition of the anchor, some $j\le s(i)<i$ satisfies $\dist_G(c_j,v)\le R_j-D/3\le R_j-\kappa$, so \eqref{eq:shell-ball} and \Cref{lem:blur-full}(iii) give $v\in Y_{j,0}\subseteq Y_{j,K}\subseteq A_{i-1}$.

Since~\eqref{eq:ldd-correspondence} holds for every index and $Y_{j,K} \subseteq X_{j,K}$ for all $j$,
   induction on $i$ gives $\bigcup_{j<i}(X_{j,K} \cap S_j) = A_{i-1}$.
   Consequently,
\[
C_i
=(X_{i,K}\cap S_i)\setminus A_{i-1}
=X_{i,K}\setminus A_{i-1}
=Y_{i,K}\setminus A_{i-1}
=Y_{i,K}\setminus\bigcup_{j<i}Y_{j,K},
\]
completing the proof.
\end{proof}

Finally, every $Y_{i,K}$ decreases over deletions, so first-cover indices only increase, even though the sets $S_i$ grow.

\subsection{Recourse and Running Time}\label{sec:decr-recourse-runtime}

We can now prove our main theorem about decremental LDDs.
\begin{proof}[Proof of \Cref{thm:mainLDD} for decremental graphs]
By \Cref{lem:ldd-firstcover} and \Cref{cor:ldd}, the algorithm maintains an LDD with slack $O(\log n)$ at every time step.

By \Cref{lem:shell-restricted}(iii), we have $S_i\setminus\{c_i\}\subseteq\bigcup_t\mathcal{A}^{(t)}_i$, and by \eqref{eq:ldd-output}, every vertex of $C_i$ lies in $S_i$. Since $S_i$ only grows and first-cover indices only increase, a vertex that leaves a cluster $C_i$ can never enter it again. As in the incremental case, the total recourse of the LDD is therefore bounded by
\[
n+\sum_i\left|\bigcup_t \mathcal{A}^{(t)}_i\right|,
\]
which in expectation is at most $O(n\log^2 n)$ by \eqref{eq:almost-improving-recourse} and linearity of expectation.

For the running time, \Cref{thm:catalogue} maintains the hopset collection in $m^{1+o(1)}$ expected total time, and \Cref{lem:partially-dynamic-anchors} maintains the anchor estimates in $(m+n)^{1+o(1)}$ total time. For each center $i$, we maintain the candidate-set process and at most $K$ blur processes, all restricted to $S_i$. Their cutoffs are $\Lambda_{\mathrm{cap}}=O(\Gamma\log n)$ and $\Lambda_{\mathrm{cap},k}\le\lceil\Gamma/2\rceil$, so by \eqref{eq:mes-work}, each process spends $n^{o(1)}$ work per stored vertex and per update of a stored edge, including root edges. Every cap is a nondecreasing multiple of the precision of its process and is bounded by $R_i+D$ or $\zeta_kD/2$, so each stored cap changes $O(\Gamma\log n)$ times, including the interpolation steps. To find the caps that change when an anchor estimate changes, we keep, for each vertex $v$ and each power of two $s$, the indices $i$ with $s(i)=s$ that store a cap of $v$ in a priority queue, keyed by the value of $\widehat\mu_s(v)$ at which one of these caps changes next. A change of $\widehat\mu_s(v)$ then costs $O(1)$ plus $O(\log n)$ per cap that changes.

For a vertex $v$, let $\operatorname{upd}_H(v)$ be the number of initial, inserted, deleted, and reweighted edges incident to $v$ over all graphs of \Cref{thm:catalogue}, and let $N_v=|\{i:v\in\bigcup_t\mathcal{A}^{(t)}_i\}|$. The processes of center $i$ store caps only for vertices of $S_i$ and their hopset neighbors. Since $S_i\subseteq\{c_i\}\cup\bigcup_t\mathcal{A}^{(t)}_i$, the total work of all processes, including promotions and cap changes, is at most
\[
n^{o(1)}\sum_{v\in V}(1+N_v)\bigl(1+\operatorname{upd}_H(v)\bigr).
\]
The sets $\mathcal{A}^{(t)}_i$ are determined by $\pi$, $\vec R$ and the update sequence, so $N_v$ is independent of the hopset randomness, and hence of $\operatorname{upd}_H(v)$. By \eqref{eq:almost-improving-recourse}, $\E[N_v]=O(\log^2n)$, and by \eqref{eq:catalogue-work}, $\E[\sum_v\operatorname{upd}_H(v)]\le m^{1+o(1)}$. Hence, the expected total work is $m^{1+o(1)}$.
\end{proof}

\subsection{Decremental Tree Embedding}\label{sec:decr-tree}

\begin{proof}[Proof of \Cref{thm:mainTree} for decremental graphs]
We maintain the tree $T$ exactly as in the proof for incremental graphs, using the decremental LDDs at every level and \Cref{lem:ldd-firstcover} in place of \Cref{lem:incremental-firstcover}. Only the edge weights require two changes.

First, we use the labels of the candidate-set processes as distance estimates. Fix a level with scale $D$, and let $x\in C_i$. By \Cref{lem:ldd-firstcover}, \eqref{eq:outer-containment} and \eqref{eq:inner-containment}, $x$ satisfies $\rho_i(x)\le D/10$ and $\mu_{s(i)}(x)\ge-D/100$. Hence the cap formula \eqref{eq:shell-cap} gives $g(x)\ge R_i+\mu_{s(i)}(x)+3D/4>R_i+D/10\ge\dist_G(c_i,x)$, and \eqref{eq:shell-sandwich} shows that the label $\tilde d(c_i,x)$ of $x$ in the candidate-set process of center $i$ satisfies
\[
 \dist_G(c_i,x)\le\tilde d(c_i,x)\le\dist_G(c_i,x)+D/100.
\]
At level $0$, we use $\tilde d(x,x)=0$, and at level $L$, we use one additional decremental SSSP data structure from $c^\star$.

Second, a running minimum over past proposed weights would contract distances, since distances only increase. Instead, we assign each tree edge the minimum of the proposed weights $\tilde d(a,x)+\tilde d(b,x)$ of the vertices $x$ currently in $C$, using their current estimates, rounded up to the next power of $2$. Every current proposed weight is at least $\dist_G(a,b)$, so $T$ does not contract distances. For every $z$ in the child cluster at level $\ell$, the edge weight is at most
\[
2\bigl(
\dist_G(z,\Center_{\ge\ell}(z))
+\dist_G(z,\Center_{\ge\ell+1}(z))
+3D_\ell/100\bigr).
\]
Compared to the incremental case, the additive term $3D_\ell/100$ is paid only if $u$ and $v$ are separated in $\mathcal{C}_{\ge\ell}$, which by \Cref{lem:weighted} happens with probability $O(w(e)/D_\ell)$ for an edge $e=(u,v)$. It therefore contributes $O(w(e))$ per level and $O(\log n)\,w(e)$ in total, so $T$ is still an $O(\log n)$-approximate probabilistic tree embedding at every time step.

Every proposed weight is nondecreasing, so its rounded value changes $O(\log n)$ times. Hence, every change of a rounded edge weight is caused by a vertex entering or leaving a cluster or by a change of a rounded proposed weight. Maintaining the proposed weights of each tree edge in a priority queue, the recourse and running time bounds follow as in the incremental case.
\end{proof}

\section*{Acknowledgment}

We used ChatGPT 5.6, 6.0, 6.1 to assist with the design and proof of the algorithms. The project started without use of LLMs, and we developed over the course of a year the necessary techniques to show the stability of MPX and exponential ball-carving techniques, the novel proof that exponential ball-carving yields tight tree embeddings, and an implementation of blurry ball growing in the incremental setting. We then used LLMs to assist with the decremental setting. Over several discussions, the LLMs also suggested a simplification of our recourse proof, which we are presenting in this work. The article was written by the authors; we used LLMs only to assist with formatting and to improve the clarity and correctness of the writing. The authors verified the correctness and originality of all content, including references.

\newpage
\bibliographystyle{alpha}
\bibliography{refs}

\appendix
\section{Further Related Work}
\label[appendix]{sec:intro-related}

\paragraph{Partially dynamic single-source shortest paths.}
The classical Even--Shiloach tree~\cite{shiloach1981line} maintains exact distances up to depth~$D$ under edge deletions in total time $O(mD)$. It underlies the previous random-shift LDDs of~\cite{forster2019dynamic}, whose running time therefore grows with the diameter parameter. In general, maintaining exact distances in partially dynamic graphs is conditionally hard~\cite{roditty2011dynamic, abboud2014popular, henzinger2015unifying, saha2025fine}, which makes approximate SSSP the natural primitive for our algorithms. For decremental graphs, Henzinger, Krinninger, and Nanongkai~\cite{henzinger2018decremental} maintain $(1+\epsilon)$-approximate SSSP in total time $m^{1+o(1)}$\footnote{Here and in the rest of this section, we state all bounds for polynomially bounded edge weights, which we assume throughout the paper.} against an oblivious adversary, and Bernstein, Probst Gutenberg, and Saranurak~\cite{bernstein2021deterministic} achieve the same deterministically; see~\cite{bernstein2011improved, henzinger2014subquadratic, bernstein2016deterministic, chuzhoy2019new} for further decremental algorithms, \cite{kyng2024dynamic} for a simpler deterministic one, and~\cite{gutenberg2020decremental, bernstein2020near} for directed graphs. For incremental graphs, after several improvements for sparse directed graphs~\cite{gutenberg2020new, chechik2021incremental, kyng2022incremental}, Liu~\cite{liu2025incremental} recently gave a deterministic algorithm that maintains $(1+\epsilon)$-approximate SSSP in directed graphs in total time $m^{1+o(1)}$, building on~\cite{chen2024almost}. Our algorithms use these SSSP data structures, as well as the decremental hopsets of~\cite{henzinger2018decremental}, as black boxes.

\paragraph{Dynamic all-pairs shortest paths and distance oracles.}
A closely related line of work maintains approximate distances between \emph{all} pairs of vertices, which is known as dynamic (approximate) APSP or as maintaining a dynamic distance oracle. Statically, every graph admits a $(2k-1)$-approximate distance oracle of size $O(kn^{1+1/k})$ with query time $O(k)$~\cite{thorup2005approximate}, which is essentially optimal assuming Erd\H{o}s' girth conjecture, and even constant query time is possible~\cite{mendel2007ramsey, chechik2014approximate}. For $k = \Theta(\log n)$, these oracles return $O(\log n)$-approximate distances using near-linear space, which matches the approximation of tree embeddings. Dynamically, exact APSP can be maintained in amortized time $\tilde{O}(n^2)$ per update~\cite{demetrescu2004new, thorup2004fully}, and $(1+\epsilon)$-approximate APSP in partially dynamic graphs in total time $\tilde{O}(mn/\epsilon)$~\cite{roditty2012dynamic, bernstein2016maintaining, henzinger2016dynamic}. Faster algorithms trade approximation for update time. In decremental graphs, Chechik~\cite{chechik2018near} maintains $((2+\epsilon)k-1)$-approximate distances in total time $mn^{1/k+o(1)}$ with query time $O(\log\log n)$; for $k = \Theta(\log n)$, this yields $O(\log n)$-approximate distances in total time $m^{1+o(1)}$. This was refined in~\cite{lacki2022near}, and Chuzhoy~\cite{chuzhoy2021decremental} obtained polylogarithmic approximation deterministically in total time $m^{1+\delta}$ for any constant $\delta > 0$. In incremental graphs, Chen, Goranci, Henzinger, Peng, and Saranurak~\cite{chen2020fast} gave a deterministic trade-off between approximation and worst-case update and query time, and Forster, Nazari, and Probst Gutenberg~\cite{forster2023deterministic} deterministically maintain polylogarithmic approximations with polylogarithmic amortized update time and query time $O(\log\log n)$.

In fully dynamic graphs, Bernstein~\cite{bernstein2009fully} maintains $(2+\epsilon)$-approximate distances with update time $m^{1+o(1)}$, and Abraham, Chechik, and Talwar~\cite{abraham2014fully} initiated the study of sublinear update times. The dynamic tree embeddings of Forster, Goranci, and Henzinger~\cite{forster2021dynamic} gave the first distance oracle with update time $o(\sqrt{m})$, achieving for instance subpolynomial approximation with subpolynomial update time. Subsequent work obtained constant approximation with small polynomial update time~\cite{forster2023bootstrapping}, deterministic algorithms~\cite{chuzhoy2023new}, and deterministic algorithms with worst-case update time, namely $2^{\mathrm{poly}(1/\epsilon)}$-approximation with update time $n^{\epsilon}$~\cite{haeupler2024dynamic} and $m^{o(1)}$-approximation with update time $m^{o(1)}$~\cite{kyng2024dynamic}. Conditional lower bounds indicate that constant approximation cannot be achieved with subpolynomial update and query time~\cite{abboud2022hardness}.

\paragraph{Reading distances off the tree.}
As for the fully dynamic embeddings of~\cite{forster2021dynamic}, our tree embeddings immediately yield distance oracles. Every tree~$T$ that we maintain dominates the metric of the current graph and is stored explicitly as a hierarchy with $L+1 = O(\log n)$ levels. Given a query $(u,v)$, we walk from the leaves $u$ and $v$ to their lowest common ancestor in time $O(\log n)$ and return $\dist_T(u,v)$, which satisfies $\dist_T(u,v) \geq \dist_G(u,v)$ and $\mathbb{E}[\dist_T(u,v)] = O(\log n) \cdot \dist_G(u,v)$. We maintain $\Theta(\log n)$ independent copies and return the smallest of their estimates. By Markov's inequality and a union bound over all pairs and all update steps, all returned estimates are then $O(\log n)$-approximate at all times with high probability. We thus obtain $O(\log n)$-approximate APSP in incremental and in decremental graphs with total update time $m^{1+o(1)}$ and query time $O(\log^2 n)$ against an oblivious adversary. For distance queries alone, comparable guarantees were known: in decremental graphs even with query time $O(\log\log n)$~\cite{chechik2018near}, and in incremental graphs deterministically and with polylogarithmic update time, albeit with a larger polylogarithmic approximation~\cite{forster2023deterministic}. A tree embedding is, however, a strictly stronger object than a distance oracle: a single tree approximates all distances simultaneously in expectation, and our trees change only $\tilde{O}(n)$ times in total. This is exactly what is needed to reduce problems such as buy-at-bulk network design~\cite{awerbuch1997buy}, group Steiner tree~\cite{garg2000polylogarithmic}, $k$-median~\cite{blelloch2012parallel}, or $\ell_1$-oblivious routing~\cite{kyng2025random} to the case of trees, and distance oracles do not provide it.

\paragraph{Dynamic trees beyond distances.}
Forster, Goranci, and Henzinger~\cite{forster2021dynamic} used their dynamic tree embeddings to obtain the first non-trivial dynamic algorithm for buy-at-bulk network design. Dynamic low-stretch trees and forests are also at the core of dynamic distance-preserving vertex sparsifiers~\cite{chen2020fast, chen2025maximum, van2023deterministic, kyng2024dynamic}, which in turn power the almost-linear time flow algorithms~\cite{chen2025maximum, van2023deterministic}; for instance, $O(\log n)$ independent dynamic probabilistic low-stretch trees directly yield such a sparsifier~\cite{kyng2024dynamic}. Kyng, Meierhans, and Probst Gutenberg~\cite{kyng2024dynamic} further maintain, deterministically, hierarchical trees whose diameter is within an $m^{o(1)}$ factor of the diameter of the graph and that embed into the graph with low congestion, with applications to decremental SSSP and approximate minimum-cost flow.

\paragraph{Recourse.}
Bounding the recourse, that is, the number of changes to the maintained solution, is a central objective in online and dynamic algorithms, both for its own sake and because algorithms that use the maintained object as a subroutine typically pay for every change. Examples include Steiner trees under terminal insertions and deletions~\cite{imase1991dynamic, megow2016power, gu2016power, gupta2014online}, submodular cover~\cite{gupta2020fully}, spanners~\cite{bhattacharya2022simple}, and clustering~\cite{lattanzi2017consistent}. For tree embeddings in the online model, where points arrive one at a time and must be embedded irrevocably, the approximation necessarily grows with the aspect ratio of the metric~\cite{indyk2010online, barta2020online}. While the models are not directly comparable, our results show that in partially dynamic graphs, total recourse $\tilde{O}(n)$ suffices to achieve the optimal $O(\log n)$-approximation.

\paragraph{Stability of random-shift clusterings and least-element lists.}
Bounds on the number of times a vertex changes its cluster in a dynamic random-shift clustering were used by Forster and Goranci~\cite{forster2019dynamic}. Our lifetime bound is stronger in that it bounds the number of pairs that are ever \emph{nearly} minimizing, which is what allows us to work with approximate distances and to bound the size of all local computations. The sets of nearly minimizing centers that we maintain are reminiscent of least-element lists~\cite{cohen1997size}, which underlie parallel and distributed constructions of FRT trees~\cite{blelloch2012parallel, khan2012efficient, friedrichs2016parallel}. The random-order argument that bounds their size also gives the near-linear time implementation of CKR partitions by Mendel and Schwob~\cite{mendel2008fast}, which our algorithms extend to exponentially distributed radii and approximate distances.

\paragraph{Other models.}
For point sets in $\mathbb{R}^d$ under insertions and deletions,~\cite{goranci2026tree} recently maintained $O_\epsilon(\log n)$-distortion tree embeddings with update time $\tilde{O}(n^\epsilon + d)$, with applications to dynamic $k$-median and earth mover's distance. In contrast to point updates in Euclidean space, a single edge update in a graph can change the distances between many pairs of vertices. For embeddings of dynamic graphs into $\ell_p$ spaces,~\cite{banihashem2024dynamic} gave a decremental algorithm with expected distortion $O(\log^2 n)$ and showed that no fully dynamic algorithm can explicitly maintain a low-distortion embedding with high probability, while~\cite{banihashem2025fully} gave fully dynamic trade-offs between expected distortion and update time. Finally, like other algorithms that output a sampled probabilistic tree embedding, our algorithms work against oblivious adversaries; see~\cite{haeupler2022adaptive} for a discussion of this limitation and for copy tree embeddings, which circumvent it in some applications.

\end{document}